\documentclass[12pt]{article}
\usepackage{amsmath,amsfonts,amssymb,graphicx,geometry,authblk,color,soul,comment,enumitem,longtable,array,float}
\usepackage{hyperref}
\usepackage[capitalize,nameinlink]{cleveref}

\DeclareMathOperator{\cof}{cof}
\newcommand{\av}[1]{\langle #1\rangle}

\makeatletter
\newcommand{\SupplementSizes}{%
  \renewcommand\normalsize{%
     \@setfontsize\normalsize\@xipt{13.6}%
     \abovedisplayskip 11\p@ \@plus3\p@ \@minus6\p@
     \abovedisplayshortskip \z@ \@plus3\p@
     \belowdisplayshortskip 6.5\p@ \@plus3.5\p@ \@minus3\p@
     \belowdisplayskip \abovedisplayskip
     \let\@listi\@listI}%
  \DeclareRobustCommand\small{%
     \@setfontsize\small\@xpt\@xiipt
     \abovedisplayskip 10\p@ \@plus2\p@ \@minus5\p@
     \abovedisplayshortskip \z@ \@plus3\p@
     \belowdisplayshortskip 6\p@ \@plus3\p@ \@minus3\p@
     \def\@listi{\leftmargin\leftmargini
                 \topsep 6\p@ \@plus2\p@ \@minus2\p@
                 \parsep 3\p@ \@plus2\p@ \@minus\p@
                 \itemsep \parsep}%
     \belowdisplayskip \abovedisplayskip}%
  \DeclareRobustCommand\footnotesize{%
     \@setfontsize\footnotesize\@ixpt{11}%
     \abovedisplayskip 8\p@ \@plus2\p@ \@minus4\p@
     \abovedisplayshortskip \z@ \@plus\p@
     \belowdisplayshortskip 4\p@ \@plus2\p@ \@minus2\p@
     \def\@listi{\leftmargin\leftmargini
                 \topsep 4\p@ \@plus2\p@ \@minus2\p@
                 \parsep 2\p@ \@plus\p@ \@minus\p@
                 \itemsep \parsep}%
     \belowdisplayskip \abovedisplayskip}%
  \DeclareRobustCommand\scriptsize{\@setfontsize\scriptsize\@viiipt{9.5}}%
  \DeclareRobustCommand\tiny{\@setfontsize\tiny\@vipt\@viipt}%
  \DeclareRobustCommand\large{\@setfontsize\large\@xiipt{14}}%
  \DeclareRobustCommand\Large{\@setfontsize\Large\@xivpt{18}}%
  \DeclareRobustCommand\LARGE{\@setfontsize\LARGE\@xviipt{22}}%
  \DeclareRobustCommand\huge{\@setfontsize\huge\@xxpt{25}}%
  \DeclareRobustCommand\Huge{\@setfontsize\Huge\@xxvpt{30}}%
  \def\@listi{\leftmargin\leftmargini
              \parsep 4.5\p@ \@plus2\p@ \@minus\p@
              \topsep 9\p@   \@plus3\p@ \@minus5\p@
              \itemsep4.5\p@ \@plus2\p@ \@minus\p@}%
  \let\@listI\@listi
  \def\@listii{\leftmargin\leftmarginii
              \labelwidth\leftmarginii
              \advance\labelwidth-\labelsep
              \topsep    4.5\p@ \@plus2\p@ \@minus\p@
              \parsep    2\p@   \@plus\p@  \@minus\p@
              \itemsep   \parsep}%
  \setlength\parindent{17\p@}%
  \setlength\smallskipamount{3\p@ \@plus 1\p@ \@minus 1\p@}%
  \setlength\medskipamount{6\p@ \@plus 2\p@ \@minus 2\p@}%
  \setlength\bigskipamount{12\p@ \@plus 4\p@ \@minus 4\p@}%
  \setlength\topskip{11\p@}%
  \setlength\maxdepth{.5\topskip}%
  \setlength\footnotesep{7.7\p@}%
  \setlength\partopsep{3\p@ \@plus 1\p@ \@minus 1\p@}%
  \normalsize}
\makeatother

\title{Polyconvex functions with AI tools}
\author{ Amin Yousefpour and Kaushik Bhattacharya}
\affil{Division of Engineering and Applied Science, California Institute of Technology, Pasadena CA 91011, USA}
\date{}

\begin{document}
\maketitle

\begin{abstract}
The seminal work of Ball \cite{ball_1976} shows that polyconvex stored energy functions with suitable growth are sufficient for existence of solutions to the boundary value problems in elasticity.  While it is not necessary, polyconvexity is the most approachable condition that we know, and thus widely used in modeling elastic solids, especially isotropic solids.  Still, it has proven to be difficult to explicitly construct polyconvex functions with low material symmetry.  This paper shows how a simple observation from group theory and AI tools (Anthropic Claude Opus 5.5) can be harnessed to obtain such functions, and how the latter can fit them to a large number of materials.
\end{abstract}

\section{Introduction}

Elasticity remains an important theory in solid mechanics.  Hyperelasticity, where the stress-strain relation derives from a stored energy density, is widely used in the study of finite deformation \cite{atkin_fox_1980,ciarlet_1988,antman_2005,steigmann_2017}.   This has received recent attention due to the study of soft materials and biological tissue \cite{holzapfel_2000,holzapfel_gasser_ogden_2000}.   It is established through the work of Ball \cite{ball_1976} that polyconvexity, along with some growth conditions, are sufficient for proving the existence of solutions in hyperelasticity (also see \cite{dacorogna_2008,schroder_neff_2010}).   This has motivated a significant activity in deriving appropriate constitutive relations, in particular stored energy densities that are polyconvex and have sufficient growth, using both classical and neural network based approaches \cite{balzani_etal_2006,thakolkaran_etal_2022,chen_guilleminot_2022,klein_etal_2022,linden_etal_2023,klein_etal_2023,linka_kuhl_2023,geuken_etal_2025,balazi_etal_2025,klein_etal_2026_advances}.  These are largely isotropic or transversely isotropic.  However, there is also a need for polyconvex functions with crystalline symmetry motivated by the study of crystalline media undergoing large deformation.  For example, multiscale modeling has enabled the study of inelastic materials, especially elastic-plastic polycrystalline media through crystal plasticity \cite{kalidindi_etal_1992,asaro_lubarda_2006,roters_etal_2010_book,liu_etal_2022}.  Here, one has to specify a stored energy density with crystalline symmetry for the underlying single crystal.  However, specifying polyconvex functions with crystalline symmetry has proven to be a significant challenge \cite{schroder_neff_2003,kambouchev_fernandez_radovitzky_2007,schroder_neff_ebbing_2008,klein_etal_2022,schroder_neff_ebbing_2010, klein_etal_2026_advances}.  Therefore, one often uses either isotropic models, or ill-posed models like the Saint Venant-Kirchhoff model.

The purpose of this short paper is twofold.  First, we address the challenge of specifying polyconvex functions for crystalline solids.  Second, we provide a simple example of  how emerging tools can be harnessed to address longstanding challenges.  We start with a simple observation from group theory and then use Anthropic Claude Opus 5.5 for the rest.   The main idea is that a group average has group symmetry (observation \ref{group} below),  a forthright consequence of group theory.  This leads to the strategy of making a list of polyconvex functions with desired growth and other properties, and then taking the group average under the relevant crystallographic group.  This idea is implicit in some previous works (e.g., \cite{kambouchev_fernandez_radovitzky_2007}), though it is not deliberately used. Note that this is  a classical model and not a neural network.  It still leads to a function with a number of coefficients making fitting difficult, but this is a task ideally suited for an AI agent.  We demonstrate the efficacy and versatility of the approach by finding a large number of materials with diverse symmetry.  The literature survey and fitting are done by an AI agent, but checked by the authors.

\section{Polyconvex functions with arbitrary material symmetry}

We specify the material by specifying the material symmetry group $\mathcal{G} \subset SO(3)$ and elastic modulus $\mathbb{C} \in {\mathbb R}^{3 \times 3 \times 3 \times 3 \times 3}_\text{symm}$.    We limit ourselves to solids and so material symmetry groups are subjects of rotations.  The subscript `symm' in the modulus denotes the usual minor and major symmetries, ${\mathbb C}_{ijkl} = {\mathbb C}_{jikl} = {\mathbb C}_{klij}$.  We also assume that the modulus is consistent with the material symmetry group.  Given these, our goal is to find a stored energy function  $W: {\mathbb R}^{3 \times 3} \to {\mathbb R}^+$ that satisfy the following conditions.

\begin{enumerate}[label=(C\arabic*),nosep]

\item \label{poly} Polyconvexity.  There exists convex $g: W: {\mathbb R}^{3 \times 3} \oplus {\mathbb R}^{3 \times 3} \oplus {\mathbb R}^+ \to {\mathbb R}^+$ such that 
\begin{equation}
W(F) = g (F, \cof F, \det F)
\end{equation}
where $\cof F$ is the cofactor of $F$ and $\det F$ is the determinant of $F$.

\item \label{grow} Growth.  There exist $a\in {\mathbb R}$, $b>0$, $p \ge 2$, $q \ge p/(p-1)$ such that
\begin{equation}
W(F) \ge a + b(|F|^p + |\cof F|^q).
\end{equation}

\item \label{orient} Orientation preservation.   $W \to \infty$ as $ \det F \to 0$.

\item \label{frame} Frame indifference.   $W(QF) = W(F)$ for all $Q \in SO(3)$.

\item \label{symm} Material symmetry.   $W(FR) = W(F)$ for all $R \in {\mathcal G}$.

\item \label{ref} Natural reference.   $W(I) =0, \frac{\partial W}{\partial F} (I) = 0$.

\item \label{mod} Elastic modulus.   $\frac{\partial^2 W}{\partial F^2} (I) = {\mathbb C}$.

\end{enumerate}

Ball \cite{ball_1976} introduced polyconvexity, and showed existence of meaningful solutions to the equations of elasticity under displacement boundary conditions if conditions \ref{poly}-\ref{frame} hold.  Conditions \ref{poly} and \ref{grow} are sufficient to ensure the existence of solutions.  Conditions \ref{orient}, \ref{frame} are natural to continuum mechanics.   Conditions \ref{symm} and \ref{mod} are material specific requirements and \ref{ref} is a common assumption used to specify the reference configuration.

Our strategy is to satisfy conditions \ref{poly}-\ref{symm} by construction and conditions \ref{ref}, \ref{mod} by fitting.  A key innovation is the strategy to satisfy \ref{symm}.

We propose the following general class of polyconvex functions.    Let ${\mathcal G} \subset SO(3)$ be a material symmetry group, ${\mathcal E} \subset {\mathbb R}^3$ be a collection of unit vectors and ${\mathcal F} \subset {\mathbb R}^3\oplus{\mathbb R}$ be a set of two orthogonal unit vectors and 
\begin{equation}
\Phi_\mu(x)=\frac2\mu\log\bigl(1+e^{\mu(x-1)}\bigr).
\end{equation}
We define
\begin{equation}
\begin{aligned}
W(F) &=  \frac{1}{|\mathcal G|} \sum_{H \in {\mathcal G}}  \widetilde W(FH) \quad \text{where} \\
\widetilde {W} (F) & = g(F, \cof F, \det F), \quad \text{and} \\
g(A, B, \delta) &=  w_0 + w_1 |A|^2  + w_2 |B|^2 + w_3 (\delta^2 - 1) - 2w_4 \log (\delta) \\
& \quad + \sum_{e \in E} w_e \Phi_{\mu_e} ( |A e|^2 )  +  \sum_{\{e,f\} \in {\mathcal F}} w_{ef}  \Phi_{\mu_{ef}} \left(  |A e| + | B f| - 1 - \log (\delta) \right), 
\end{aligned}
\end{equation}
with constants $w_\alpha \ge 0$ (except the inessential $w_0$ which we add to satisfy the convention $W(I)=0$), and  $\mu_\beta > 0$.

Note that the first four terms are isotropic (i.e., invariant under $SO(3)$) and thus invariant under any material symmetry group, and thus the anisotropy comes from the last two terms.  The penultimate term provides additional stiffness to uniaxial stretch in the direction $e$, while the last to a stretch in the $e-f$ plane.  In this work, we use the following:
\begin{itemize}[nosep]
\item ${\mathcal E}$ is the set of all vectors with components $0, \pm 1, \pm 2$ (up to scaling) in a rectangular Cartesian basis where $\{0,0,1\}$ is aligned with the c-axis of a crystal.  This leads to 49 vectors: $ \av{100} (3), \av{110} (6), \av{111} (4), \av{211} (12), \av{210} (12)$ and $\av{221} (12)$ where $\av{uvw}$ is the set of all distinct vectors generated by components $\{\pm u, \pm v, \pm w\}$ and its permutations, and the parenthesis provides the number of distinct vectors.  
\item ${\mathcal F}$ is the set of all perpendicular pairs where the components of the first vector are $\{0,0,1\}$ or $\{1, 1, 0\}$ and its permutations, and the components of the second vector are $\{1, 1, 0\}$ and its permutations and its scalings  in a rectangular Cartesian basis.  This leads to  12 pairs: $\{\av{100},\av{110} \} (6) $ and $\{ \av{110},\av{110} \} (6) $.
\end{itemize}
\vspace{0.1in}

We now show that the proposed function satisfies the requirements.    In order to do so, we make two observations.
\begin{enumerate}[label=(O\arabic*),nosep]

\item \label{convex} If $f, g: {\mathbb R}^n \to {\mathbb R}$ are convex, then $\alpha f + \beta g$ is convex if $\alpha,\beta >0$.  Further, if $f: {\mathbb R} \to {\mathbb R}$ is convex and monotone increasing, and $g: {\mathbb R}^n \to {\mathbb R}$ is convex, then $f\circ g$ is convex.

\item \label{group}  Group averages have group symmetry.  Specifically, if $f: {\mathbb R}^{3 \times 3} \to {\mathbb R}$, and $\mathcal G$ is a group under matrix multiplication, then,
\begin{equation}
\bar f (F) := \frac{1}{|\mathcal G|} \sum_{H \in {\mathcal G}} f(FH) \quad \implies \bar f(F) = \bar f(FH) \ \forall \ H \in {\mathcal G}
\end{equation}
where $|\mathcal G|$ is the number of elements in $\mathcal G$.

\end{enumerate}
We are now ready to verify conditions \ref{poly}-\ref{symm}.  Note that $\Phi_\mu$ is convex and increasing when $\mu \ge 0$.  Therefore, from observation \ref{convex}, $g$ is convex and thus $ \widetilde W$ and $W$ are polyconvex satisfying \ref{poly}.  The growth \ref{grow} is satisfied for $p=2,q=2$.  We satisfy orientation preservation \ref{orient} due to the fifth term if $w_4 > 0$, and frame indifference \ref{frame} by construction.  Material symmetry \ref{symm} follows from the observation \ref{group}.

We close by noting that this choice of  polyconvex functions and directions are somewhat arbitrary, and other choices can lead to similar results.

\section{Finding and fitting materials}

\begin{table}
\centering\small
\caption{The 200 crystals by Laue class. \label{tab:mat}}
\label{tab:crystals}\vspace{4pt}
\begin{tabular}{llr>{\raggedright\arraybackslash}p{10.6cm}}
\hline
system & Laue class & & crystals\\
\hline
cubic & \(m\bar3m\) & 63 & Ni, Cu, Al, W, Si, Cr, NaCl, MgO, Ag, Au, Fe, Nb, Ta, Mo, V, Pt, Ge, diamond, GaAs, LiF, SrTiO\(_{3}\), spinel, pyrope, UO\(_{2}\), TiC, ZnS, Pb, Li, Pd, Rh, Ir, Ni\(_{3}\)Al, CMSX-4, Ni\(_{3}\)Fe, Ni\(_{3}\)Ga, Ni\(_{3}\)Ge, CuZn, Cu-22.7Zn, Cu\(_{3}\)Au, Fe-15Ni-15Cr, Na, MnO, NaF, KF, CaF\(_{2}\), SrF\(_{2}\), BaF\(_{2}\), KCl, CsCl, CsI, AgCl, LiCl, InSb, GaSb, GaP, CdTe, Ni-46.2Cu, Ta\(_{70}\)W\(_{30}\), CoTi, Y\(_{3}\)Al\(_{5}\)O\(_{12}\), ThO\(_{2}\), ZrC, CuCl\\
cubic & \(m\bar3\) & 9 & pyrite, NaClO\(_{3}\), Y\(_{2}\)O\(_{3}\), Bi\(_{12}\)SiO\(_{20}\), FeSi, CoSi, ZrW\(_{2}\)O\(_{8}\), Bi\(_{12}\)GeO\(_{20}\), Er\(_{2}\)O\(_{3}\)\\
hexagonal & \(6/mmm\) & 32 & Mg, Ti, Zn, Cd, Be, Zr, Co, Re, Hf, Gd, Sc, Tl, ZnO, BeO, AlN, GaN, graphite, ice, Lu, TiB\(_{2}\), SiC-6H, BN-h, ZnS-w, CdSe, ZrB\(_{2}\), CrB\(_{2}\), TaSi\(_{2}\), NbSi\(_{2}\), Os, MgZn\(_{2}\), GaS, GaSe\\
hexagonal & \(6/m\) & 4 & fluorapatite, LiIO\(_{3}\), LiKSO\(_{4}\), \(\beta\)-Si\(_{3}\)N\(_{4}\)\\
trigonal & \(\bar3m\) & 24 & quartz, corundum, calcite, LiNbO\(_{3}\), Bi, Sb, As, LiTaO\(_{3}\), Bi\(_{2}\)Te\(_{3}\), magnesite, NaNO\(_{3}\), tourmaline, Te, Se, berlinite, langasite, brucite, rhodochrosite, siderite, alunite, portlandite, ettringite, eskolaite, phase D\\
trigonal & \(\bar3\) & 4 & akimotoite, dolomite, phenakite, ankerite\\
tetragonal & \(4/mmm\) & 14 & rutile, TeO\(_{2}\), Sn, zircon, stishovite, KDP, BaTiO\(_{3}\), cassiterite, In, MgF\(_{2}\), NiF\(_{2}\), ZnF\(_{2}\), CdGeAs\(_{2}\), PETN\\
tetragonal & \(4/m\) & 7 & CaWO\(_{4}\), PbMoO\(_{4}\), CaMoO\(_{4}\), SrMoO\(_{4}\), LiYF\(_{4}\), LiGdF\(_{4}\), NaBi(MoO\(_{4}\))\(_{2}\)\\
orthorhombic & \(mmm\) & 22 & forsterite, \(\alpha\)-U, aragonite, olivine, topaz, orthoenstatite, andalusite, sillimanite, cordierite, bridgmanite, natrolite, chrysoberyl, barite, celestite, fayalite, tephroite, \(\delta\)-AlOOH, Co\(_{2}\)SiO\(_{4}\), zoisite, lawsonite, DyScO\(_{3}\), diaspore\\
monoclinic & \(2/m\) & 14 & sanidine, orthoclase, diopside, amphibole, tremolite, glaucophane, jadeite, omphacite, omphacite-Jd, hedenbergite, muscovite, Ga\(_{2}\)O\(_{3}\), phase Egg, KY(WO\(_{4}\))\(_{2}\)\\
triclinic & \(\bar1\) & 7 & albite, labradorite, anorthite, chalcanthite, oligoclase, andesine, bytownite\\
\hline
\end{tabular}
\end{table}

We used Claude Opus 5.5 to conduct a literature search, find single crystal materials where all elastic moduli are measured, verify the information to eliminate hallucinations, and fit the model to  satisfy \ref{ref} and \ref{mod}.  We found 200 materials with various symmetries listed in Table \ref{tab:mat}.  The  measured elastic moduli, their sources and the coefficients used to fit them are given in the supplementary materials.  The fit is exact in all cases.

The coefficients for each material are fixed by the conditions at \(F=I\): zero stress (6 equations) and the measured elastic moduli as the tangent (21 equations). At \(F=I\) every stretch equals one, \(\Phi_\mu'(1)=1\) and \(\Phi_\mu''(1)=\mu/2\), so a term \(w\,\Phi_\mu\) contributes to the stress in proportion to \(w\) and to the moduli through \(w\) and \(s=w\mu\).  Note that $w, \mu >0 $ if and only if $w, s > 0$, and therefore we use \(w\) and \(s\) as unknowns.  The 27 equations are then linear. We also impose the following restrictions to obtain reasonable coefficients:  \(\mu_{\min}\le\mu\le\mu_{\max}\) or \(\mu_{\min}w\le s\le\mu_{\max}w\), and \(w_1, w_2, w_3 \ge 10^{-6}K_V\), where \(K_V\) is the Voigt bulk modulus. If we have multiple solutions, we take the solution with the least total weight. This is a linear program with at most 126 unknowns, which we solve with the HiGHS solver~\cite{huangfu_hall_2018}
through SciPy's \texttt{linprog}. We solve it with \(\mu_{\max}=8,16,32,\dots,512\) in turn and keep the first bound for which it has a solution, so that no term is sharper than needed.
%

The elastic constants of the 200 crystals were collected and verified  in multiple steps.   The wall-clock time and number of tokens are given in Table \ref{tab:costs}.  First, a fresh Claude Opus 5.5 agent (Claude Code, effort ``high'', no prior context), with instructions on how many crystalline materials to find in each material symmetry group, searched the literature for measured room-temperature single-crystal stiffnesses and their primary sources.  Second, to verify the results and eliminate hallucinations, the agent was  asked to give a downloadable link to every source it had used.   Either the agent or the authors downloaded all the sources (167 papers).   Third, the agent read the constants directly from the downloaded sources, recorded them on a separate sheet, and compared each entry with the initial search.  The authors checked every entry against the original papers and found two errors, which were corrected.  In both cases, the image quality of the scanned original source was poor.  The corrected sheet was used for fitting.

We gave a new Claude Code session  only a written description of the model and of its calibration, together with the file of measured moduli, and asked it to write the code and fit the 200 materials. It wrote 278 lines of Python and ran them once. Its code and results were double-checked with the authors' own code to make sure that they are correct and free of bugs. 

%
%
%
%

\begin{table} 
\centering
\caption{The cost of various tasks in Claude Opus 5.5 \label{tab:costs}}
\begin{tabular}{ccc}
\hline
Task & Time$^1$ (min) & Tokens (millions)\\
\hline
Code and fitting & 3  & 0.437 \\
Collecting literature data & 36 & 169 \\
Downloadable link & 5 & 15\\
Recording data on a separate sheet & 10 & 52 \\
\hline
\multicolumn{3}{p{5in}}{\small 1.  The active  compute time in Claude.  The actual wall-clock time was longer as license restrictions imposed limits on the number of tokens per day.}
\end{tabular}
\end{table}

\paragraph{Acknowledgements}  We gratefully acknowledge the financial support of the Office of Naval Research through MURI grant No.\ N00014-23-1-2654 and the MCE Center for AutoFab of the California Institute of Technology


\clearpage
\SupplementSizes
\setlength{\parskip}{3pt}
\setcounter{page}{1}
\setcounter{section}{0}
\setcounter{table}{0}
\setcounter{equation}{0}
\renewcommand{\thepage}{S\arabic{page}}
\renewcommand{\thetable}{S\arabic{table}}
\renewcommand{\thesection}{S\arabic{section}}
\renewcommand{\theHsection}{S\arabic{section}}
\renewcommand{\theHtable}{S\arabic{table}}
\renewcommand{\theHequation}{S\arabic{equation}}

\begin{center}
\large
Polyconvex functions with AI tools\\
Amin Yousefpour and Kaushik Bhattacharya\\
\vspace{0.5in}

\LARGE \bf Supplementary Materials
\vspace{0.5in}
\end{center}

\section{Energy Function}
We recall our polyconvex function.
\begin{equation} \label{eq:1}
\begin{aligned}
W(F) &=  \frac{1}{|\mathcal G|} \sum_{H \in {\mathcal G}}  \widetilde W(FH) \quad \text{where} \\
\widetilde {W} (F) & = g(F, \cof F, \det F), \quad \text{and} \\
g(A, B, \delta) &=  w_0 + w_1 |A|^2  + w_2 |B|^2 + w_3 (\delta^2 - 1) - 2w_4 \log (\delta) \\
& \quad + \sum_{e \in E} w_e \Phi_{\mu_e} ( |A e|^2 )  +  \sum_{\{e,f\} \in {\mathcal F}} w_{ef}  \Phi_{\mu_{ef}} \left(  |A e| + | B f| - 1 - \log (\delta) \right), 
\end{aligned}
\end{equation}
with constants $w_\alpha \ge 0$ (except the inessential $w_0$ which we add to satisfy the convention $W(I)=0$), and  $\mu_\beta > 0$ where
\begin{equation}
\Phi_\mu(x)=\frac2\mu\log\bigl(1+e^{\mu(x-1)}\bigr).
\end{equation}
and 
\begin{itemize}[nosep]
\item ${\mathcal E}$ is the set of all vectors with components $0, \pm 1, \pm 2$ (up to scaling) in a rectangular Cartesian basis where $\{0,0,1\}$ is aligned with the c-axis of a crystal.  This leads to 49 vectors: $ \av{100} (3), \av{110} (6), \av{111} (4), \av{211} (12), \av{210} (12)$ and $\av{221} (12)$ where $\av{uvw}$ is the set of all distinct vectors generated by components $\{\pm u, \pm v, \pm w\}$ and its permutations, and the parenthesis provides the number of distinct vectors.  
\item ${\mathcal F}$ is the set of all perpendicular pairs where the components of the first vector are $\{0,0,1\}$ or $\{1, 1, 0\}$ and its permutations, and the components of the second vector are $\{1, 1, 0\}$ and its permutations and its scalings  in a rectangular Cartesian basis.  This leads to  12 pairs: $\{\av{100},\av{110} \} (6) $ and $\{ \av{110},\av{110} \} (6) $.
\end{itemize}

\section{Elastic Constants}

Tables S1-S8 give the independent constants of every crystal in GPa, with the paper they are taken from, in the Cartesian frame of that paper: \(e_3\) along \(c\), with the 2-fold axis along \(e_1\) for the \(\bar3m\) crystals and along \(e_2\) for the monoclinic ones. The six triclinic feldspars (albite, oligoclase, andesine, labradorite, bytownite, anorthite) are given in the frame \(e_1\parallel a^\ast\), \(e_2\parallel b\), \(e_3=e_1\times e_2\) of their papers, in which \(e_3\) is not along \(c\). 
A value marked \(^\dagger\) is not explicit in the cited paper but follows from values given there: \(C_{12}=C_{11}-2C_{66}\) or \(C_{12}=C_{11}-2C'\) from the given shear constant (Cr, Na, Zr, Sc, Bi\(_2\)Te\(_3\), tourmaline, LiIO\(_3\)); \(C_{11}\) and \(C_{12}\) from the given combinations
\(C_L=(C_{11}+C_{12}+2C_{44})/2\), \(C'=(C_{11}-C_{12})/2\) and \(C_{44}\) (Ni-46.2Cu, Fe, Pd, Cu-22.7Zn), and for
Ni, whose \(C'\) is not given, \(C_{12}=2C_L-C_{11}-2C_{44}\) from the given \(C_{11}\), \(C_L\) and \(C_{44}\);
the inverse of the given compliances (Cu\(_3\)Au, BaTiO\(_3\), and NaClO\(_3\), whose \(s_{11}\) and \(s_{12}\) the
paper obtains by its Eq.~(15) from the given compliances of two oriented crystals); \(\rho v^2\) from the given
sound velocities and density (Ge); for the \(C_{44}\) of Ni, the mean of two given values; and for the \(C_{13}\)
of Zr, the inverse-variance weighted mean of two given values, as in the paper. Where a paper gives a constant
differently in its abstract and in a table (\(C_{11}\) of chalcanthite, UO\(_2\) and Re, \(C_{12}\), \(C_{13}\) and
\(C_{33}\) of fluorapatite, \(C_{13}\) of NiF\(_2\); at most 0.7\% apart), we take the value of the abstract.
The values of crystals added or replaced during the check were read a
second time, independently, from the same source. For DyScO\(_3\) the paper gives \(C_{12}\), \(C_{13}\), \(C_{23}\)
twice, in two different orders; we take those of its Eq.~(5), which reproduce its Young's modulus along \([001]\). The
signs of the constants that change when the sense of an axis is reversed are those of the cited paper: \(C_{14}\) and
\(C_{15}\) of the trigonal crystals, \(C_{16}\) of the tetragonal ones, \(C_{15}\), \(C_{25}\), \(C_{35}\) and
\(C_{46}\) of the monoclinic ones (which change together), and the twelve triclinic constants \(C_{i4}\),
\(C_{i5}\), \(C_{i6}\) (\(i\le3\)), \(C_{45}\), \(C_{46}\), \(C_{56}\) (eight of which change when one axis is
reversed). The paper on Se and Te gives only \(|C_{14}|\) (we take it positive), and the paper on LiGdF\(_4\)
assumes the sign of \(C_{16}\). These signs do not affect the fits: reversing the sense of an axis is a reflection in
a coordinate plane (reversing both \(C_{14}\) and \(C_{15}\) is a half-turn about \(e_3\)), which maps the pool and
the pair set onto themselves.

{\scriptsize\setlength{\tabcolsep}{2.5pt}
\begin{longtable}{lrrrl|lrrrl} 
\caption[Elastic constants (GPa) of the cubic crystals, Laue class \(m\bar3m\) and \(m\bar3\) (the last 9)]{Elastic constants (GPa) of the cubic crystals, Laue class \(m\bar3m\) and \(m\bar3\) (the last 9). Not listed, fixed by symmetry: \(C_{22}=C_{33}=C_{11}\), \(C_{13}=C_{23}=C_{12}\), \(C_{55}=C_{66}=C_{44}\); all other constants are zero.}\\\hline
crystal & \(C_{11}\) & \(C_{12}\) & \(C_{44}\) & ref. & crystal & \(C_{11}\) & \(C_{12}\) & \(C_{44}\) & ref.\\\hline
\endfirsthead
\caption[]{Elastic constants (GPa) of the cubic crystals, Laue class \(m\bar3m\) and \(m\bar3\) (the last 9), continued. Not listed, fixed by symmetry: \(C_{22}=C_{33}=C_{11}\), \(C_{13}=C_{23}=C_{12}\), \(C_{55}=C_{66}=C_{44}\); all other constants are zero.}\\\hline
crystal & \(C_{11}\) & \(C_{12}\) & \(C_{44}\) & ref. & crystal & \(C_{11}\) & \(C_{12}\) & \(C_{44}\) & ref.\\\hline
\endhead
\hline\endfoot
Ni & 248.1 & 154.9\(^\dagger\) & 124.2\(^\dagger\) & \cite{Epstein1965} & Cu & 168.39 & 121.42 & 75.39 & \cite{OvertonGaffney1955}\\
Al & 106.75 & 60.41 & 28.34 & \cite{Thomas1968} & W & 522.39 & 204.37 & 160.58 & \cite{Lowrie1967}\\
Si & 165.78 & 63.94 & 79.62 & \cite{McSkimin1964} & Cr & 350 & 67.8\(^\dagger\) & 100.8 & \cite{Bolef1963}\\
NaCl & 48.7 & 13.11 & 12.66 & \cite{Lewis1967} & MgO & 297.8 & 95.1 & 155.8 & \cite{Yoneda1990}\\
Ag & 124 & 94 & 46.5 & \cite{Chang1966} & Au & 192.5 & 163 & 42.4 & \cite{Chang1966}\\
Fe & 233.1\(^\dagger\) & 135.4\(^\dagger\) & 117.8 & \cite{Rayne1961} & Nb & 246 & 134 & 28.7 & \cite{Bolef1961}\\
Ta & 260.91 & 157.43 & 81.82 & \cite{Featherston1963} & Mo & 462 & 158 & 109 & \cite{Dickinson1967}\\
V & 228 & 119 & 42.6 & \cite{Bolef1961} & Pt & 348.7 & 245.8 & 73.4 & \cite{Kamada2019}\\
\end{longtable}}

{\scriptsize\setlength{\tabcolsep}{2.5pt}
\begin{longtable}{lrrrrrl}
\caption[Elastic constants (GPa) of the hexagonal crystals, Laue class \(6/mmm\) and \(6/m\) (the last 4)]{Elastic constants (GPa) of the hexagonal crystals, Laue class \(6/mmm\) and \(6/m\) (the last 4). Not listed, fixed by symmetry: \(C_{22}=C_{11}\), \(C_{23}=C_{13}\), \(C_{55}=C_{44}\), \(C_{66}=(C_{11}-C_{12})/2\); all other constants are zero.}\\\hline
crystal & \(C_{11}\) & \(C_{12}\) & \(C_{13}\) & \(C_{33}\) & \(C_{44}\) & ref.\\\hline
\endfirsthead
\caption[]{Elastic constants (GPa) of the hexagonal crystals, Laue class \(6/mmm\) and \(6/m\) (the last 4), continued. Not listed, fixed by symmetry: \(C_{22}=C_{11}\), \(C_{23}=C_{13}\), \(C_{55}=C_{44}\), \(C_{66}=(C_{11}-C_{12})/2\); all other constants are zero.}\\\hline
crystal & \(C_{11}\) & \(C_{12}\) & \(C_{13}\) & \(C_{33}\) & \(C_{44}\) & ref.\\\hline
\endhead
\hline\endfoot
Mg & 59.28 & 25.9 & 21.57 & 61.35 & 16.32 & \cite{ErosSmith1961}\\
Ti & 162.4 & 92 & 69 & 180.7 & 46.7 & \cite{FisherRenken1964}\\
Zn & 163.7 & 36.4 & 53 & 63.5 & 38.8 & \cite{AlersNeighbours1958}\\
Cd & 114.5 & 39.5 & 39.9 & 50.85 & 19.85 & \cite{ChangHimmel1966Cd}\\
Be & 293.6 & 26.8 & 14 & 356.7 & 162.2 & \cite{Migliori2004}\\
Zr & 143.5 & 72.5\(^\dagger\) & 65.4\(^\dagger\) & 164.9 & 32.07 & \cite{FisherRenken1964}\\
Co & 307.1 & 165 & 102.7 & 358.1 & 75.5 & \cite{McSkimin1955}\\
Re & 612.5 & 270 & 206 & 682.7 & 162.5 & \cite{ShepardSmith1965}\\
\end{longtable}}

{\scriptsize\setlength{\tabcolsep}{2.5pt}
\begin{longtable}{lrrrrrrrl}
\caption[Elastic constants (GPa) of the trigonal crystals, Laue class \(\bar3m\) and \(\bar3\) (the last 4)]{Elastic constants (GPa) of the trigonal crystals, Laue class \(\bar3m\) and \(\bar3\) (the last 4). Not listed, fixed by symmetry: \(C_{22}=C_{11}\), \(C_{23}=C_{13}\), \(C_{24}=-C_{14}\), \(C_{55}=C_{44}\), \(C_{56}=C_{14}\), \(C_{66}=(C_{11}-C_{12})/2\), and for \(\bar3\) also \(C_{25}=C_{46}=-C_{15}\) (\(C_{15}=0\) for \(\bar3m\)); all other constants are zero.}\\\hline
crystal & \(C_{11}\) & \(C_{12}\) & \(C_{13}\) & \(C_{14}\) & \(C_{15}\) & \(C_{33}\) & \(C_{44}\) & ref.\\\hline
\endfirsthead
\caption[]{Elastic constants (GPa) of the trigonal crystals, Laue class \(\bar3m\) and \(\bar3\) (the last 4), continued. Not listed, fixed by symmetry: \(C_{22}=C_{11}\), \(C_{23}=C_{13}\), \(C_{24}=-C_{14}\), \(C_{55}=C_{44}\), \(C_{56}=C_{14}\), \(C_{66}=(C_{11}-C_{12})/2\), and for \(\bar3\) also \(C_{25}=C_{46}=-C_{15}\) (\(C_{15}=0\) for \(\bar3m\)); all other constants are zero.}\\\hline
crystal & \(C_{11}\) & \(C_{12}\) & \(C_{13}\) & \(C_{14}\) & \(C_{15}\) & \(C_{33}\) & \(C_{44}\) & ref.\\\hline
\endhead
\hline\endfoot
quartz & 86.76 & 6.868 & 11.85 & \(-\)18.02 &  & 105.46 & 58.14 & \cite{Ogi2006}\\
corundum & 496.8 & 163.6 & 110.9 & \(-\)23.5 &  & 498.1 & 147.4 & \cite{Wachtman1960}\\
calcite & 149.4 & 57.9 & 53.5 & \(-\)20 &  & 85.2 & 34.1 & \cite{Chen2001}\\
LiNbO\(_{3}\) & 199.5 & 55.27 & 67.67 & 8.7 &  & 235.2 & 59.48 & \cite{Ogi2002}\\
Bi & 63.5 & 24.7 & 24.5 & 7.23 &  & 38.1 & 11.3 & \cite{Eckstein1960}\\
Sb & 99.4 & 30.9 & 26.4 & 21.6 &  & 44.5 & 39.5 & \cite{EpsteinDeBretteville1965}\\
As & 130.2 & 30.3 & 64.3 & \(-\)3.71 &  & 58.7 & 22.5 & \cite{PaceSaunders1971}\\
LiTaO\(_{3}\) & 229.8 & 44 & 81.2 & \(-\)10.4 &  & 279.8 & 96.8 & \cite{SmithWelsh1971}\\
\end{longtable}}

{\scriptsize\setlength{\tabcolsep}{2.5pt}
\begin{longtable}{lrrrrrrrl}
\caption[Elastic constants (GPa) of the tetragonal crystals, Laue class \(4/mmm\) and \(4/m\) (the last 7)]{Elastic constants (GPa) of the tetragonal crystals, Laue class \(4/mmm\) and \(4/m\) (the last 7). Not listed, fixed by symmetry: \(C_{22}=C_{11}\), \(C_{23}=C_{13}\), \(C_{55}=C_{44}\), and for \(4/m\) also \(C_{26}=-C_{16}\) (\(C_{16}=0\) for \(4/mmm\)); all other constants are zero.}\\\hline
crystal & \(C_{11}\) & \(C_{12}\) & \(C_{13}\) & \(C_{16}\) & \(C_{33}\) & \(C_{44}\) & \(C_{66}\) & ref.\\\hline
\endfirsthead
\caption[]{Elastic constants (GPa) of the tetragonal crystals, Laue class \(4/mmm\) and \(4/m\) (the last 7), continued. Not listed, fixed by symmetry: \(C_{22}=C_{11}\), \(C_{23}=C_{13}\), \(C_{55}=C_{44}\), and for \(4/m\) also \(C_{26}=-C_{16}\) (\(C_{16}=0\) for \(4/mmm\)); all other constants are zero.}\\\hline
crystal & \(C_{11}\) & \(C_{12}\) & \(C_{13}\) & \(C_{16}\) & \(C_{33}\) & \(C_{44}\) & \(C_{66}\) & ref.\\\hline
\endhead
\hline\endfoot
rutile & 268 & 175 & 147 &  & 484 & 123.8 & 190.2 & \cite{Isaak1998}\\
TeO\(_{2}\) & 55.75 & 51.1 & 22.9 &  & 106.6 & 26.6 & 65.8 & \cite{Ogi2004}\\
Sn & 72.3 & 59.4 & 35.8 &  & 88.4 & 22 & 24 & \cite{RayneChandrasekhar1960}\\
zircon & 428 & 75 & 151 &  & 484 & 113.5 & 46.9 & \cite{Luu2025}\\
stishovite & 453 & 211 & 203 &  & 776 & 252 & 302 & \cite{Weidner1982}\\
KDP & 79.32 & 18.65 & 9.1 &  & 52.99 & 13.71 & 6.15 & \cite{Singh2024}\\
BaTiO\(_{3}\) & 275\(^\dagger\) & 179\(^\dagger\) & 152\(^\dagger\) &  & 165\(^\dagger\) & 54.3\(^\dagger\) & 113\(^\dagger\) & \cite{BerlincourtJaffe1958}\\
cassiterite & 261.7 & 177.2 & 155.5 &  & 449.6 & 103.07 & 207.4 & \cite{ChangGraham1975}\\
\end{longtable}}

{\scriptsize\setlength{\tabcolsep}{2.5pt}
\begin{longtable}{lrrrrrrrrrl}
\caption[Elastic constants (GPa) of the orthorhombic crystals, Laue class \(mmm\)]{Elastic constants (GPa) of the orthorhombic crystals, Laue class \(mmm\). All nine non-zero constants are listed; the other constants are zero.}\\\hline
crystal & \(C_{11}\) & \(C_{22}\) & \(C_{33}\) & \(C_{12}\) & \(C_{13}\) & \(C_{23}\) & \(C_{44}\) & \(C_{55}\) & \(C_{66}\) & ref.\\\hline
\endfirsthead
\caption[]{Elastic constants (GPa) of the orthorhombic crystals, Laue class \(mmm\), continued. All nine non-zero constants are listed; the other constants are zero.}\\\hline
crystal & \(C_{11}\) & \(C_{22}\) & \(C_{33}\) & \(C_{12}\) & \(C_{13}\) & \(C_{23}\) & \(C_{44}\) & \(C_{55}\) & \(C_{66}\) & ref.\\\hline
\endhead
\hline\endfoot
forsterite & 327.3 & 200.4 & 235.4 & 67.3 & 69.1 & 73.2 & 67 & 81.2 & 80.7 & \cite{Sumino1977}\\
\(\alpha\)-U & 214.7 & 198.6 & 267.1 & 46.5 & 21.8 & 107.6 & 124.4 & 73.4 & 74.3 & \cite{FisherMcSkimin1958}\\
aragonite & 171.1 & 110.1 & 98.4 & 60.3 & 27.8 & 41.9 & 39.3 & 24.2 & 40.2 & \cite{Liu2005}\\
olivine & 320.5 & 196.5 & 233.5 & 68.1 & 71.6 & 76.8 & 64 & 77 & 78.7 & \cite{Abramson1997}\\
topaz & 286 & 353.4 & 289.6 & 124.6 & 83.7 & 83.4 & 110.2 & 131.9 & 133.2 & \cite{Tennakoon2018}\\
orthoenstatite & 233 & 171 & 216 & 73 & 56 & 50 & 83 & 79 & 77 & \cite{Jackson1999}\\
andalusite & 233.4 & 289 & 380.1 & 81.4 & 116.2 & 97.7 & 99.5 & 87.8 & 112.3 & \cite{VaughanWeidner1978}\\
sillimanite & 287.3 & 231.9 & 388.4 & 94.7 & 83.4 & 158.6 & 122.4 & 80.7 & 89.3 & \cite{VaughanWeidner1978}\\
\end{longtable}}

{\scriptsize\setlength{\tabcolsep}{2.5pt}
\begin{longtable}{lrrrrrrrrrrrrrl}
\caption[Elastic constants (GPa) of the monoclinic crystals, Laue class \(2/m\)]{Elastic constants (GPa) of the monoclinic crystals, Laue class \(2/m\). All thirteen non-zero constants are listed (2-fold axis along \(e_2\)); the other constants are zero.}\\\hline
crystal & \(C_{11}\) & \(C_{22}\) & \(C_{33}\) & \(C_{12}\) & \(C_{13}\) & \(C_{23}\) & \(C_{44}\) & \(C_{55}\) & \(C_{66}\) & \(C_{15}\) & \(C_{25}\) & \(C_{35}\) & \(C_{46}\) & ref.\\\hline
\endfirsthead
\caption[]{Elastic constants (GPa) of the monoclinic crystals, Laue class \(2/m\), continued. All thirteen non-zero constants are listed (2-fold axis along \(e_2\)); the other constants are zero.}\\\hline
crystal & \(C_{11}\) & \(C_{22}\) & \(C_{33}\) & \(C_{12}\) & \(C_{13}\) & \(C_{23}\) & \(C_{44}\) & \(C_{55}\) & \(C_{66}\) & \(C_{15}\) & \(C_{25}\) & \(C_{35}\) & \(C_{46}\) & ref.\\\hline
\endhead
\hline\endfoot
sanidine & 69.3 & 176.2 & 160.8 & 41.6 & 24 & 14.3 & 19.2 & 19.4 & 33.4 & 0.3 & \(-\)9.4 & 7.1 & \(-\)11.5 & \cite{Waeselmann2016}\\
orthoclase & 67.8 & 181.2 & 158.4 & 40.4 & 25 & 20.6 & 21.1 & 19.4 & 33.1 & \(-\)1.1 & \(-\)12.9 & 10.6 & \(-\)11.6 & \cite{Waeselmann2016}\\
diopside & 228.1 & 181.1 & 245.4 & 78.8 & 70.2 & 61.1 & 78.9 & 68.2 & 78.1 & 7.9 & 5.9 & 39.7 & 6.4 & \cite{IsaakOhno2003}\\
amphibole & 133.6 & 193.4 & 225.8 & 50.9 & 43.1 & 58.3 & 75.5 & 47.5 & 50.4 & \(-\)0.8 & \(-\)10.8 & \(-\)30.3 & 3.8 & \cite{BrownAbramson2016}\\
tremolite & 108.6 & 191.6 & 230.8 & 48.4 & 37.7 & 59.2 & 77 & 50 & 48.6 & 1 & \(-\)5.6 & \(-\)29.6 & 7.9 & \cite{BrownAbramson2016}\\
glaucophane & 122.3 & 231.5 & 254.6 & 45.7 & 37.2 & 74.9 & 79.6 & 52.8 & 51.2 & 2.3 & \(-\)4.8 & \(-\)23.7 & 8.9 & \cite{Bezacier2010}\\
jadeite & 265.4 & 247 & 274 & 85 & 66 & 87 & 85.8 & 69.3 & 93 & 5.4 & 17 & 28.7 & 14.6 & \cite{Hao2019}\\
omphacite & 231.7 & 202 & 255.2 & 85 & 77 & 58 & 78.4 & 68.9 & 73.6 & 7.8 & 6 & 39.5 & 6.3 & \cite{Hao2019}\\
\end{longtable}}

{\scriptsize\setlength{\tabcolsep}{2.5pt}
\begin{longtable}{lrrrrrrrrrrrl}
\caption[Elastic constants (GPa) of the triclinic crystals, Laue class \(\bar1\), \(C_{11}\) to \(C_{26}\)]{Elastic constants (GPa) of the triclinic crystals, Laue class \(\bar1\), \(C_{11}\) to \(C_{26}\). All 21 constants of a triclinic crystal are independent.}\\\hline
crystal & \(C_{11}\) & \(C_{12}\) & \(C_{13}\) & \(C_{14}\) & \(C_{15}\) & \(C_{16}\) & \(C_{22}\) & \(C_{23}\) & \(C_{24}\) & \(C_{25}\) & \(C_{26}\) & ref.\\\hline
\endfirsthead
\caption[]{Elastic constants (GPa) of the triclinic crystals, Laue class \(\bar1\), \(C_{11}\) to \(C_{26}\), continued. All 21 constants of a triclinic crystal are independent.}\\\hline
crystal & \(C_{11}\) & \(C_{12}\) & \(C_{13}\) & \(C_{14}\) & \(C_{15}\) & \(C_{16}\) & \(C_{22}\) & \(C_{23}\) & \(C_{24}\) & \(C_{25}\) & \(C_{26}\) & ref.\\\hline
\endhead
\hline\endfoot
albite & 69.9 & 34 & 30.8 & 5.1 & \(-\)2.4 & \(-\)0.9 & 183.5 & 5.5 & \(-\)3.9 & \(-\)7.7 & \(-\)5.8 & \cite{Brown2006}\\
labradorite & 120.3 & 54.4 & 40.8 & 9.2 & 2.3 & \(-\)10.1 & 193.5 & 16.1 & 0.9 & 3.1 & \(-\)2.9 & \cite{BrownAngelRoss2016}\\
anorthite & 132.2 & 64 & 55.3 & 9.5 & 5.1 & \(-\)10.8 & 200.2 & 31.9 & 7.5 & 3.5 & \(-\)7.2 & \cite{BrownAngelRoss2016}\\
chalcanthite & 56.5 & 26.53 & 32.1 & \(-\)3.27 & \(-\)0.76 & \(-\)3.89 & 43.29 & 34.7 & \(-\)0.68 & \(-\)2.06 & 2.01 & \cite{Krishnan1970}\\
oligoclase & 87.1 & 43.9 & 35.4 & 6.1 & \(-\)0.4 & \(-\)0.6 & 174.9 & 18 & \(-\)5.9 & \(-\)2.9 & \(-\)6.5 & \cite{BrownAngelRoss2016}\\
andesine & 96.2 & 46.1 & 38.4 & 5.9 & \(-\)0.2 & \(-\)0.4 & 189.4 & 15.4 & \(-\)7 & \(-\)5.1 & \(-\)6.8 & \cite{BrownAngelRoss2016}\\
bytownite & 120.4 & 56.6 & 49.9 & 9 & 3.2 & \(-\)3 & 191.6 & 26.3 & 2.1 & 5.4 & \(-\)9.9 & \cite{BrownAngelRoss2016}\\
\end{longtable}}

{\scriptsize\setlength{\tabcolsep}{2.5pt}
\begin{longtable}{lrrrrrrrrrrl} 
\caption[Elastic constants (GPa) of the triclinic crystals, Laue class \(\bar1\), \(C_{33}\) to \(C_{66}\)]{Elastic constants (GPa) of the triclinic crystals, Laue class \(\bar1\), \(C_{33}\) to \(C_{66}\). All 21 constants of a triclinic crystal are independent.}\\\hline
crystal & \(C_{33}\) & \(C_{34}\) & \(C_{35}\) & \(C_{36}\) & \(C_{44}\) & \(C_{45}\) & \(C_{46}\) & \(C_{55}\) & \(C_{56}\) & \(C_{66}\) & ref.\\\hline
\endfirsthead
\caption[]{Elastic constants (GPa) of the triclinic crystals, Laue class \(\bar1\), \(C_{33}\) to \(C_{66}\), continued. All 21 constants of a triclinic crystal are independent.}\\\hline
crystal & \(C_{33}\) & \(C_{34}\) & \(C_{35}\) & \(C_{36}\) & \(C_{44}\) & \(C_{45}\) & \(C_{46}\) & \(C_{55}\) & \(C_{56}\) & \(C_{66}\) & ref.\\\hline
\endhead
\hline\endfoot
albite & 179.5 & \(-\)8.7 & 7.1 & \(-\)9.8 & 24.9 & \(-\)2.4 & \(-\)7.2 & 26.8 & 0.5 & 33.5 & \cite{Brown2006}\\
labradorite & 171.9 & \(-\)0.9 & 2.2 & \(-\)0.3 & 24 & 0.7 & 0.3 & 35.5 & 3.2 & 37.3 & \cite{BrownAngelRoss2016}\\
anorthite & 163.9 & 6.6 & 0.5 & 1.6 & 24.6 & 3 & \(-\)2.2 & 36.6 & 5.2 & 36 & \cite{BrownAngelRoss2016}\\
chalcanthite & 56.89 & \(-\)4.44 & \(-\)2.1 & \(-\)1.59 & 17.29 & 0.88 & 0.32 & 12.18 & \(-\)2.65 & 10.04 & \cite{Krishnan1970}\\
oligoclase & 166.1 & \(-\)2.9 & 4.6 & \(-\)10.7 & 22.9 & \(-\)1.3 & \(-\)5.2 & 29 & 0.8 & 35 & \cite{BrownAngelRoss2016}\\
andesine & 171.9 & 2.2 & 7.2 & \(-\)9.8 & 23.6 & \(-\)1.1 & \(-\)4.8 & 33.1 & 1.4 & 35.5 & \cite{BrownAngelRoss2016}\\
bytownite & 163.7 & 1.7 & 1.7 & \(-\)8.1 & 23.3 & 0.8 & 0.9 & 32.8 & 4.5 & 35 & \cite{BrownAngelRoss2016}\\
\end{longtable}}

\section{Calibrated parameters}
\label{sec:params}

Tables S9-S32 list, for each crystal system, the least-weight solution of
every crystal, one column per crystal: the weights \(w_1\) to \(w_4\) in GPa and, for each line and pair term used by
one of the crystals of the table, a row with its weight \(w\) in GPa and a row with its sharpness \(\mu\). We use
\(\mu_{\min}=0.1\). Weight and sharpness correspond to the two
program weights \(w'=w\mu/\mu_{\max}\) and \(w''=w-w'\). A dash marks a term with zero
weight. Pool directions related by a rotation of \(G\) give the same term after the average in~\eqref{eq:1}, and so do
such pairs. The program therefore has one weight and one sharpness for each set of related directions or pairs, and
the tables list them under the first direction or pair of the set, in the Cartesian crystal frame. In~\eqref{eq:1},
that direction or pair carries the listed \(w\) and \(\mu\), and the others of the set carry zero weight. Finally,
\(w_0=-3(w_1+w_2)-2\log2\sum w/\mu\), the sum over the listed terms.

{\scriptsize\setlength{\tabcolsep}{3pt}
\begin{longtable}{lrrrrrrrrr}
\caption{Parameters, cubic crystals (1 of 8).}\\\hline
 & Ni & Cu & Al & W & Si & Cr & NaCl & MgO & Ag\\\hline
\endfirsthead
\caption[]{Parameters, cubic crystals (1 of 8), continued.}\\\hline
 & Ni & Cu & Al & W & Si & Cr & NaCl & MgO & Ag\\\hline
\endhead
\hline\endfoot
\(w_1\) & 1.9e-4 & 1.4e-4 & 7.6e-5 & 3.1e-4 & 9.8e-5 & 1.6e-4 & 2.5e-5 & 1.6e-4 & 1.0e-4\\
\(w_2\) & 1.9e-4 & 1.4e-4 & 7.6e-5 & 3.1e-4 & 9.8e-5 & 1.6e-4 & 2.5e-5 & 1.6e-4 & 1.0e-4\\
\(w_3\) & 16.6 & 16.8 & 10.5 & 26.3 & 2.63 & 2.99 & 1.53 & 1.6e-4 & 15.1\\
\(w_4\) & 34.5 & 27.3 & 15.6 & 57.1 & 15.7 & 25.5 & 4.36 & 23.7 & 21.7\\
\(w_{[100]}\) & 4.04 & 0.928 & 4.9 & 36.6 & 9.27 & 36 & 4.55 & 18.5 & 0.735\\
\(\mu_{[100]}\) & 8 & 8 & 8 & 8 & 8 & 8 & 8 & 8 & 8\\
\(w_{[111]}\) & 49.7 & 30.6 & 10.3 & 55.7 & 30 & 31.4 & 3.94 & 52.7 & 18.8\\
\(\mu_{[111]}\) & 8 & 8 & 8 & 8 & 8 & 8 & 8 & 8 & 8\\
\(w_{([110],[1\bar{1}0])}\) & -- & -- & -- & -- & -- & -- & -- & 7.93 & --\\
\(\mu_{([110],[1\bar{1}0])}\) & -- & -- & -- & -- & -- & -- & -- & 8 & --\\
\end{longtable}}

{\scriptsize\setlength{\tabcolsep}{3pt}
\begin{longtable}{lrrrrrrrrr}
\caption{Parameters, cubic crystals (2 of 8).}\\\hline
 & Au & Fe & Nb & Ta & Mo & V & Pt & Ge & diamond\\\hline
\endfirsthead
\caption[]{Parameters, cubic crystals (2 of 8), continued.}\\\hline
 & Au & Fe & Nb & Ta & Mo & V & Pt & Ge & diamond\\\hline
\endhead
\hline\endfoot
\(w_1\) & 1.7e-4 & 1.7e-4 & 1.7e-4 & 1.9e-4 & 2.6e-4 & 1.6e-4 & 2.8e-4 & 7.5e-5 & 4.4e-4\\
\(w_2\) & 1.7e-4 & 1.7e-4 & 1.7e-4 & 1.9e-4 & 2.6e-4 & 1.6e-4 & 2.8e-4 & 7.5e-5 & 4.4e-4\\
\(w_3\) & 33.2 & 13.1 & 30.1 & 25.6 & 24.4 & 23.7 & 49.3 & 0.725 & 4.4e-4\\
\(w_4\) & 39.2 & 30.4 & 37.8 & 39 & 48.7 & 32.8 & 61.7 & 11.6 & 48.5\\
\(w_{[100]}\) & 1.01 & 5.31 & 15.3 & 9.34 & 38.8 & 13.6 & 9.97 & 6.98 & 95.8\\
\(\mu_{[100]}\) & 8 & 8 & 8 & 8 & 8 & 8 & 8 & 8 & 8\\
\(w_{[111]}\) & 17.1 & 46.7 & 7.57 & 30.9 & 34 & 13.7 & 27.3 & 25.5 & 49.7\\
\(\mu_{[111]}\) & 8 & 8 & 8 & 8 & 8 & 8 & 8 & 8 & 8\\
\(w_{([110],[1\bar{1}0])}\) & -- & -- & -- & -- & -- & -- & -- & -- & 214\\
\(\mu_{([110],[1\bar{1}0])}\) & -- & -- & -- & -- & -- & -- & -- & -- & 8\\
\end{longtable}}

{\scriptsize\setlength{\tabcolsep}{3pt}
\begin{longtable}{lrrrrrrrrr}
\caption{Parameters, cubic crystals (3 of 8).}\\\hline
 & GaAs & LiF & SrTiO\(_{3}\) & spinel & pyrope & UO\(_{2}\) & TiC & ZnS & Pb\\\hline
\endfirsthead
\caption[]{Parameters, cubic crystals (3 of 8), continued.}\\\hline
 & GaAs & LiF & SrTiO\(_{3}\) & spinel & pyrope & UO\(_{2}\) & TiC & ZnS & Pb\\\hline
\endhead
\hline\endfoot
\(w_1\) & 7.5e-5 & 6.5e-5 & 1.7e-4 & 2.0e-4 & 1.7e-4 & 2.1e-4 & 2.4e-4 & 7.8e-5 & 4.5e-5\\
\(w_2\) & 7.5e-5 & 6.5e-5 & 1.7e-4 & 2.0e-4 & 1.7e-4 & 2.1e-4 & 2.4e-4 & 7.8e-5 & 4.5e-5\\
\(w_3\) & 3.25 & 6.5e-5 & 6.4 & 11.5 & 13.7 & 23.2 & 2.4e-4 & 8.21 & 7.47\\
\(w_4\) & 12.6 & 9.69 & 28.6 & 34.3 & 31.4 & 41.1 & 36.3 & 15 & 8.7\\
\(w_{[100]}\) & 5.18 & 5.52 & 23.3 & 6.83 & 21.4 & 37.9 & 49.3 & 2.24 & --\\
\(\mu_{[100]}\) & 8 & 8 & 8 & 8 & 8 & 8 & 8 & 8 & --\\
\(w_{[111]}\) & 22.9 & 23.5 & 43.4 & 61.5 & 31.6 & 15.9 & 59.6 & 18.3 & 3.3\\
\(\mu_{[111]}\) & 8 & 8 & 8 & 8 & 8 & 8 & 8 & 8 & 16\\
\(w_{[210]}\) & -- & -- & -- & -- & -- & -- & -- & -- & 0.413\\
\(\mu_{[210]}\) & -- & -- & -- & -- & -- & -- & -- & -- & 16\\
\(w_{([110],[1\bar{1}0])}\) & -- & 0.854 & -- & -- & -- & -- & 0.101 & -- & --\\
\(\mu_{([110],[1\bar{1}0])}\) & -- & 8 & -- & -- & -- & -- & 8 & -- & --\\
\end{longtable}}

{\scriptsize\setlength{\tabcolsep}{3pt}
\begin{longtable}{lrrrrrrrrr}
\caption{Parameters, cubic crystals (4 of 8).}\\\hline
 & Li & Pd & Rh & Ir & Ni\(_{3}\)Al & CMSX-4 & Ni\(_{3}\)Fe & Ni\(_{3}\)Ga & Ni\(_{3}\)Ge\\\hline
\endfirsthead
\caption[]{Parameters, cubic crystals (4 of 8), continued.}\\\hline
 & Li & Pd & Rh & Ir & Ni\(_{3}\)Al & CMSX-4 & Ni\(_{3}\)Fe & Ni\(_{3}\)Ga & Ni\(_{3}\)Ge\\\hline
\endhead
\hline\endfoot
\(w_1\) & 1.2e-5 & 1.9e-4 & 2.7e-4 & 3.5e-4 & 1.7e-4 & 1.9e-4 & 1.9e-4 & 1.5e-4 & 1.8e-4\\
\(w_2\) & 1.2e-5 & 1.9e-4 & 2.7e-4 & 3.5e-4 & 1.7e-4 & 1.9e-4 & 1.9e-4 & 1.5e-4 & 1.8e-4\\
\(w_3\) & 0.808 & 31.2 & 17.2 & 17.8 & 14.4 & 17.2 & 16.7 & 11.4 & 18.2\\
\(w_4\) & 1.19 & 41.4 & 46.9 & 60.3 & 31.7 & 35.5 & 34.6 & 26.4 & 34.8\\
\(w_{[100]}\) & -- & 1.9 & 18.8 & 31.5 & 1.08 & 2.96 & 4.75 & 1.47 & 10.1\\
\(\mu_{[100]}\) & -- & 8 & 8 & 8 & 8 & 8 & 8 & 8 & 8\\
\(w_{[111]}\) & 1.11 & 28.8 & 70.2 & 96.1 & 50.9 & 52 & 49 & 43.6 & 39.4\\
\(\mu_{[111]}\) & 32 & 8 & 8 & 8 & 8 & 8 & 8 & 8 & 8\\
\(w_{[210]}\) & 0.0484 & -- & -- & -- & -- & -- & -- & -- & --\\
\(\mu_{[210]}\) & 32 & -- & -- & -- & -- & -- & -- & -- & --\\
\end{longtable}}

{\scriptsize\setlength{\tabcolsep}{3pt}
\begin{longtable}{lrrrrrrrrr}
\caption{Parameters, cubic crystals (5 of 8).}\\\hline
 & CuZn & Cu-22.7Zn & Cu\(_{3}\)Au & Fe-15Ni-15Cr & Na & MnO & NaF & KF & CaF\(_{2}\)\\\hline
\endfirsthead
\caption[]{Parameters, cubic crystals (5 of 8), continued.}\\\hline
 & CuZn & Cu-22.7Zn & Cu\(_{3}\)Au & Fe-15Ni-15Cr & Na & MnO & NaF & KF & CaF\(_{2}\)\\\hline
\endhead
\hline\endfoot
\(w_1\) & 1.2e-4 & 1.2e-4 & 1.6e-4 & 1.6e-4 & 6.9e-6 & 1.6e-4 & 4.8e-5 & 3.2e-5 & 8.5e-5\\
\(w_2\) & 1.2e-4 & 1.2e-4 & 1.6e-4 & 1.6e-4 & 6.9e-6 & 1.6e-4 & 4.8e-5 & 3.2e-5 & 8.5e-5\\
\(w_3\) & 8.63 & 11.9 & 22.8 & 10.7 & 0.636 & 17.2 & 2.15 & 2.39 & 6.94\\
\(w_4\) & 12.2 & 17.9 & 32.5 & 28.5 & 0.827 & 30.7 & 8.14 & 5.72 & 15.5\\
\(w_{[100]}\) & -- & -- & 2.58 & 0.49 & -- & 10.8 & 8.96 & 6.82 & 16.2\\
\(\mu_{[100]}\) & -- & -- & 8 & 8 & -- & 8 & 8 & 8 & 8\\
\(w_{[111]}\) & 10.4 & 15.5 & 26.4 & 53 & 0.533 & 29.5 & 8.99 & 3.18 & 9.42\\
\(\mu_{[111]}\) & 32 & 16 & 8 & 8 & 32 & 8 & 8 & 8 & 8\\
\(w_{[210]}\) & 0.45 & 2.46 & -- & -- & 0.041 & -- & -- & -- & --\\
\(\mu_{[210]}\) & 32 & 16 & -- & -- & 32 & -- & -- & -- & --\\
\end{longtable}}

{\scriptsize\setlength{\tabcolsep}{3pt}
\begin{longtable}{lrrrrrrrrr}
\caption{Parameters, cubic crystals (6 of 8).}\\\hline
 & SrF\(_{2}\) & BaF\(_{2}\) & KCl & CsCl & CsI & AgCl & LiCl & InSb & GaSb\\\hline
\endfirsthead
\caption[]{Parameters, cubic crystals (6 of 8), continued.}\\\hline
 & SrF\(_{2}\) & BaF\(_{2}\) & KCl & CsCl & CsI & AgCl & LiCl & InSb & GaSb\\\hline
\endhead
\hline\endfoot
\(w_1\) & 7.1e-5 & 5.6e-5 & 1.8e-5 & 1.8e-5 & 1.3e-5 & 4.4e-5 & 3.2e-5 & 4.7e-5 & 5.6e-5\\
\(w_2\) & 7.1e-5 & 5.6e-5 & 1.8e-5 & 1.8e-5 & 1.3e-5 & 4.4e-5 & 3.2e-5 & 4.7e-5 & 5.6e-5\\
\(w_3\) & 6.57 & 6.07 & 1.09 & 1.2 & 0.803 & 8.37 & 1.48 & 3.89 & 2.67\\
\(w_4\) & 13.3 & 10.9 & 3.11 & 3.21 & 2.21 & 9.98 & 5.37 & 8.53 & 9.51\\
\(w_{[100]}\) & 9.93 & 5.6 & 4.81 & 3.71 & 2.29 & 3.14 & 1.99 & 2.18 & 3.89\\
\(\mu_{[100]}\) & 8 & 8 & 8 & 8 & 8 & 8 & 8 & 8 & 8\\
\(w_{[111]}\) & 10.3 & 8.84 & 1.26 & 2.29 & 1.94 & 1.67 & 9.66 & 11.8 & 16.6\\
\(\mu_{[111]}\) & 8 & 8 & 8 & 8 & 8 & 8 & 8 & 8 & 8\\
\end{longtable}}

{\scriptsize\setlength{\tabcolsep}{3pt}
\begin{longtable}{lrrrrrrrrr}
\caption{Parameters, cubic crystals (7 of 8).}\\\hline
 & GaP & CdTe & Ni-46.2Cu & Ta\(_{70}\)W\(_{30}\) & CoTi & Y\(_{3}\)Al\(_{5}\)O\(_{12}\) & ThO\(_{2}\) & ZrC & CuCl\\\hline
\endfirsthead
\caption[]{Parameters, cubic crystals (7 of 8), continued.}\\\hline
 & GaP & CdTe & Ni-46.2Cu & Ta\(_{70}\)W\(_{30}\) & CoTi & Y\(_{3}\)Al\(_{5}\)O\(_{12}\) & ThO\(_{2}\) & ZrC & CuCl\\\hline
\endhead
\hline\endfoot
\(w_1\) & 9.0e-5 & 4.3e-5 & 1.6e-4 & 2.2e-4 & 1.5e-4 & 1.8e-4 & 1.9e-4 & 2.2e-4 & 3.9e-5\\
\(w_2\) & 9.0e-5 & 4.3e-5 & 1.6e-4 & 2.2e-4 & 1.5e-4 & 1.8e-4 & 1.9e-4 & 2.2e-4 & 3.9e-5\\
\(w_3\) & 3.97 & 5.78 & 17.6 & 29 & 20.6 & 9.6 & 17.4 & 1.22 & 6.63\\
\(w_4\) & 15.1 & 8.74 & 31.7 & 44.7 & 31.3 & 31.4 & 36.2 & 34 & 8.55\\
\(w_{[100]}\) & 6.2 & 0.856 & 1.71 & 16.5 & 5.86 & 25.4 & 32.6 & 45.4 & 0.267\\
\(\mu_{[100]}\) & 8 & 8 & 8 & 8 & 8 & 8 & 8 & 8 & 8\\
\(w_{[111]}\) & 27.1 & 8.02 & 40.8 & 30.5 & 26.2 & 40 & 23.6 & 52.8 & 5.49\\
\(\mu_{[111]}\) & 8 & 8 & 8 & 8 & 8 & 8 & 8 & 8 & 8\\
\end{longtable}}

{\scriptsize\setlength{\tabcolsep}{3pt}
\begin{longtable}{lrrrrrrrrr}
\caption{Parameters, cubic crystals (8 of 8).}\\\hline
 & pyrite & NaClO\(_{3}\) & Y\(_{2}\)O\(_{3}\) & Bi\(_{12}\)SiO\(_{20}\) & FeSi & CoSi & ZrW\(_{2}\)O\(_{8}\) & Bi\(_{12}\)GeO\(_{20}\) & Er\(_{2}\)O\(_{3}\)\\\hline
\endfirsthead
\caption[]{Parameters, cubic crystals (8 of 8), continued.}\\\hline
 & pyrite & NaClO\(_{3}\) & Y\(_{2}\)O\(_{3}\) & Bi\(_{12}\)SiO\(_{20}\) & FeSi & CoSi & ZrW\(_{2}\)O\(_{8}\) & Bi\(_{12}\)GeO\(_{20}\) & Er\(_{2}\)O\(_{3}\)\\\hline
\endhead
\hline\endfoot
\(w_1\) & 1.5e-4 & 2.6e-5 & 1.5e-4 & 6.3e-5 & 1.8e-4 & 2.0e-4 & 7.4e-5 & 6.3e-5 & 1.8e-4\\
\(w_2\) & 1.5e-4 & 2.6e-5 & 1.5e-4 & 6.3e-5 & 1.8e-4 & 2.0e-4 & 7.4e-5 & 6.3e-5 & 1.8e-4\\
\(w_3\) & 1.5e-4 & 1.87 & 15.9 & 4.6 & 8.08 & 14.6 & 8.16 & 4.6 & 24.3\\
\(w_4\) & 20.3 & 4.58 & 28.8 & 11.3 & 30.4 & 36.2 & 14.4 & 11.3 & 37.2\\
\(w_{[100]}\) & 45.6 & 4.56 & 11.2 & 13.8 & 21.5 & 23.9 & 10.5 & 13.3 & 10.9\\
\(\mu_{[100]}\) & 8 & 8 & 8 & 8 & 8 & 8 & 8 & 8 & 8\\
\(w_{[111]}\) & 15.3 & 3.54 & 27.5 & 6.31 & 45.4 & 40.9 & 8.36 & 6.81 & 27.8\\
\(\mu_{[111]}\) & 8 & 8 & 8 & 8 & 8 & 8 & 8 & 8 & 8\\
\(w_{([110],[1\bar{1}0])}\) & 22.7 & -- & -- & -- & -- & -- & -- & -- & --\\
\(\mu_{([110],[1\bar{1}0])}\) & 8 & -- & -- & -- & -- & -- & -- & -- & --\\
\end{longtable}}

{\scriptsize\setlength{\tabcolsep}{3pt}
\begin{longtable}{lrrrrrrrrr}
\caption{Parameters, hexagonal crystals (1 of 4).}\\\hline
 & Mg & Ti & Zn & Cd & Be & Zr & Co & Re & Hf\\\hline
\endfirsthead
\caption[]{Parameters, hexagonal crystals (1 of 4), continued.}\\\hline
 & Mg & Ti & Zn & Cd & Be & Zr & Co & Re & Hf\\\hline
\endhead
\hline\endfoot
\(w_1\) & 3.5e-5 & 1.1e-4 & 7.5e-5 & 5.8e-5 & 1.2e-4 & 9.5e-5 & 1.9e-4 & 3.6e-4 & 1.1e-4\\
\(w_2\) & 3.5e-5 & 1.1e-4 & 7.5e-5 & 5.8e-5 & 1.2e-4 & 9.5e-5 & 1.9e-4 & 3.6e-4 & 1.1e-4\\
\(w_3\) & 3.78 & 16.7 & 5.59 & 6.96 & 1.2e-4 & 12.5 & 30 & 39.2 & 10.9\\
\(w_4\) & 6.67 & 21.6 & 9.63 & 10.8 & 12 & 19 & 35.9 & 68.3 & 20.1\\
\(w_{[100]}\) & 2.14 & 9.52 & -- & 1.05 & -- & 5.5 & 12.1 & 47.8 & 5.6\\
\(\mu_{[100]}\) & 8 & 8 & -- & 8 & -- & 8 & 8 & 8 & 8\\
\(w_{[001]}\) & -- & 3.38 & -- & -- & -- & -- & 5.62 & -- & --\\
\(\mu_{[001]}\) & -- & 8 & -- & -- & -- & -- & 8 & -- & --\\
\(w_{[211]}\) & -- & -- & 11.3 & -- & -- & -- & -- & -- & --\\
\(\mu_{[211]}\) & -- & -- & 16 & -- & -- & -- & -- & -- & --\\
\(w_{[01\bar{2}]}\) & 3.04 & 1.87 & 0.509 & 0.272 & 14.7 & 8.01 & -- & 36.5 & 10.1\\
\(\mu_{[01\bar{2}]}\) & 8 & 8 & 16 & 8 & 8 & 8 & -- & 8 & 8\\
\(w_{[221]}\) & 3.5 & -- & 0.313 & 10.2 & 21.4 & 6.05 & -- & 2.85 & 11.8\\
\(\mu_{[221]}\) & 8 & -- & 16 & 8 & 8 & 8 & -- & 8 & 8\\
\(w_{([100],[011])}\) & -- & -- & -- & -- & 26.7 & 2.24 & 26.1 & 1.79 & 0.944\\
\(\mu_{([100],[011])}\) & -- & -- & -- & -- & 8 & 0.1 & 0.1 & 0.1 & 0.1\\
\(w_{([001],[1\bar{1}0])}\) & 0.144 & 0.0969 & 3.43 & 4.97 & 9.15 & -- & 13.6 & -- & --\\
\(\mu_{([001],[1\bar{1}0])}\) & 8 & 8 & 0.1 & 0.1 & 8 & -- & 8 & -- & --\\
\(w_{([110],[1\bar{1}0])}\) & -- & -- & 4.23 & 2.64 & 3.97 & -- & -- & -- & --\\
\(\mu_{([110],[1\bar{1}0])}\) & -- & -- & 16 & 8 & 8 & -- & -- & -- & --\\
\(w_{([011],[01\bar{1}])}\) & 1.53 & 13.8 & -- & -- & 26.3 & 1.03 & 16.2 & 21.8 & 5.76\\
\(\mu_{([011],[01\bar{1}])}\) & 8 & 8 & -- & -- & 8 & 8 & 8 & 8 & 8\\
\end{longtable}}

{\scriptsize\setlength{\tabcolsep}{3pt}
\begin{longtable}{lrrrrrrrrr}
\caption{Parameters, hexagonal crystals (2 of 4).}\\\hline
 & Gd & Sc & Tl & ZnO & BeO & AlN & GaN & graphite & ice\\\hline
\endfirsthead
\caption[]{Parameters, hexagonal crystals (2 of 4), continued.}\\\hline
 & Gd & Sc & Tl & ZnO & BeO & AlN & GaN & graphite & ice\\\hline
\endhead
\hline\endfoot
\(w_1\) & 3.8e-5 & 5.7e-5 & 3.6e-5 & 1.4e-4 & 2.2e-4 & 2.1e-4 & 2.1e-4 & 2.8e-4 & 8.9e-6\\
\(w_2\) & 3.8e-5 & 5.7e-5 & 3.6e-5 & 1.4e-4 & 2.2e-4 & 2.1e-4 & 2.1e-4 & 2.8e-4 & 8.9e-6\\
\(w_3\) & 3 & 6.6 & 8.35 & 23.1 & 4.98 & 15.9 & 16.6 & 2.8e-4 & 1.21\\
\(w_4\) & 6.73 & 10.6 & 8.39 & 30.2 & 35 & 36.4 & 37.3 & 0.818 & 1.79\\
\(w_{[100]}\) & 2.45 & 7.65 & 0.00597 & 7.94 & 22.7 & 18.6 & 21.3 & 2.42 & 0.973\\
\(\mu_{[100]}\) & 8 & 8 & 32 & 8 & 8 & 8 & 8 & 512 & 8\\
\(w_{[001]}\) & -- & 1.38 & 0.0914 & -- & -- & -- & -- & 0.0123 & --\\
\(\mu_{[001]}\) & -- & 8 & 32 & -- & -- & -- & -- & 512 & --\\
\(w_{[01\bar{2}]}\) & 3.94 & 2.99 & -- & 7.49 & 32.4 & 19 & 21.9 & 0.0227 & 0.71\\
\(\mu_{[01\bar{2}]}\) & 8 & 8 & -- & 8 & 8 & 8 & 8 & 512 & 8\\
\(w_{[221]}\) & 4.79 & -- & -- & 6.14 & 35 & 23.7 & 19 & -- & 0.056\\
\(\mu_{[221]}\) & 8 & -- & -- & 8 & 8 & 8 & 8 & -- & 8\\
\(w_{([100],[011])}\) & -- & -- & 1.46 & -- & -- & -- & -- & -- & --\\
\(\mu_{([100],[011])}\) & -- & -- & 0.1 & -- & -- & -- & -- & -- & --\\
\(w_{([001],[1\bar{1}0])}\) & 0.0789 & 0.474 & 0.611 & 1.04 & 0.399 & 5.22 & 2.24 & 1.57 & 0.0113\\
\(\mu_{([001],[1\bar{1}0])}\) & 8 & 8 & 32 & 8 & 8 & 8 & 8 & 8.4 & 8\\
\(w_{([110],[1\bar{1}0])}\) & -- & -- & -- & -- & -- & -- & -- & 1.33 & --\\
\(\mu_{([110],[1\bar{1}0])}\) & -- & -- & -- & -- & -- & -- & -- & 512 & --\\
\(w_{([011],[01\bar{1}])}\) & 1.78 & 6.17 & 0.702 & 5.25 & 7.31 & 15.2 & 7.71 & -- & 0.358\\
\(\mu_{([011],[01\bar{1}])}\) & 8 & 8 & 32 & 8 & 8 & 8 & 8 & -- & 8\\
\end{longtable}}

{\scriptsize\setlength{\tabcolsep}{3pt}
\begin{longtable}{lrrrrrrrrr}
\caption{Parameters, hexagonal crystals (3 of 4).}\\\hline
 & Lu & TiB\(_{2}\) & SiC-6H & BN-h & ZnS-w & CdSe & ZrB\(_{2}\) & CrB\(_{2}\) & TaSi\(_{2}\)\\\hline
\endfirsthead
\caption[]{Parameters, hexagonal crystals (3 of 4), continued.}\\\hline
 & Lu & TiB\(_{2}\) & SiC-6H & BN-h & ZnS-w & CdSe & ZrB\(_{2}\) & CrB\(_{2}\) & TaSi\(_{2}\)\\\hline
\endhead
\hline\endfoot
\(w_1\) & 4.8e-5 & 2.5e-4 & 2.2e-4 & 2.2e-4 & 7.7e-5 & 5.4e-5 & 2.4e-4 & 2.5e-4 & 1.9e-4\\
\(w_2\) & 4.8e-5 & 2.5e-4 & 2.2e-4 & 2.2e-4 & 7.7e-5 & 5.4e-5 & 2.4e-4 & 2.5e-4 & 1.9e-4\\
\(w_3\) & 3.77 & 2.5e-4 & 2.2e-4 & 2.2e-4 & 9.69 & 9.11 & 2.4e-4 & 8.77 & 5.26\\
\(w_4\) & 8.5 & 30.7 & 31.1 & 1.27 & 15 & 11.5 & 31.8 & 37.8 & 29.6\\
\(w_{[100]}\) & -- & -- & 36.8 & 3.73 & 9.47 & 4.19 & -- & 10.6 & --\\
\(\mu_{[100]}\) & -- & -- & 8 & 256 & 8 & 8 & -- & 8 & --\\
\(w_{[001]}\) & -- & -- & -- & -- & 1.17 & 0.777 & -- & -- & --\\
\(\mu_{[001]}\) & -- & -- & -- & -- & 8 & 8 & -- & -- & --\\
\end{longtable}}

{\scriptsize\setlength{\tabcolsep}{3pt}
\begin{longtable}{lrrrrrrrrr}
\caption{Parameters, hexagonal crystals (4 of 4).}\\\hline
 & NbSi\(_{2}\) & Os & MgZn\(_{2}\) & GaS & GaSe & fluorapatite & LiIO\(_{3}\) & LiKSO\(_{4}\) & \(\beta\)-Si\(_{3}\)N\(_{4}\)\\\hline
\endfirsthead
\caption[]{Parameters, hexagonal crystals (4 of 4), continued.}\\\hline
 & NbSi\(_{2}\) & Os & MgZn\(_{2}\) & GaS & GaSe & fluorapatite & LiIO\(_{3}\) & LiKSO\(_{4}\) & \(\beta\)-Si\(_{3}\)N\(_{4}\)\\\hline
\endhead
\hline\endfoot
\(w_1\) & 1.9e-4 & 4.1e-4 & 5.9e-5 & 4.4e-5 & 3.9e-5 & 9.4e-5 & 4.5e-5 & 3.7e-5 & 2.6e-4\\
\(w_2\) & 1.9e-4 & 4.1e-4 & 5.9e-5 & 4.4e-5 & 3.9e-5 & 9.4e-5 & 4.5e-5 & 3.7e-5 & 2.6e-4\\
\(w_3\) & 3.98 & 17.3 & 6.95 & 1.91 & 1.81 & 11 & 4.6 & 4.68 & 28.6\\
\(w_4\) & 29 & 66.8 & 11.1 & 4.72 & 4.28 & 17.5 & 8.36 & 6.85 & 47.7\\
\(w_{[100]}\) & -- & -- & 8.23 & 7.67 & 6.07 & -- & 1.12 & 3.58 & 33.4\\
\(\mu_{[100]}\) & -- & -- & 8 & 16 & 16 & -- & 8 & 8 & 8\\
\(w_{[001]}\) & -- & -- & 3.23 & 0.217 & -- & -- & -- & 0.141 & 15.2\\
\(\mu_{[001]}\) & -- & -- & 8 & 16 & -- & -- & -- & 8 & 8\\
\end{longtable}}

{\scriptsize\setlength{\tabcolsep}{3pt}
\begin{longtable}{lrrrrrrrrrr}
\caption{Parameters, trigonal crystals (1 of 3).}\\\hline
 & quartz & corundum & calcite & LiNbO\(_{3}\) & Bi & Sb & As & LiTaO\(_{3}\) & Bi\(_{2}\)Te\(_{3}\) & magnesite\\\hline
\endfirsthead
\caption[]{Parameters, trigonal crystals (1 of 3), continued.}\\\hline
 & quartz & corundum & calcite & LiNbO\(_{3}\) & Bi & Sb & As & LiTaO\(_{3}\) & Bi\(_{2}\)Te\(_{3}\) & magnesite\\\hline
\endhead
\hline\endfoot
\(w_1\) & 3.8e-5 & 2.5e-4 & 7.9e-5 & 1.1e-4 & 3.5e-5 & 4.6e-5 & 7.1e-5 & 1.3e-4 & 3.7e-5 & 1.2e-4\\
\(w_2\) & 3.8e-5 & 2.5e-4 & 7.9e-5 & 1.1e-4 & 3.5e-5 & 4.6e-5 & 7.1e-5 & 1.3e-4 & 3.7e-5 & 1.2e-4\\
\(w_3\) & 3.8e-5 & 14.1 & 8.15 & 9.76 & 4.04 & 1.23 & 10.6 & 7.55 & 2.06 & 7.4\\
\(w_4\) & 3.97 & 42.1 & 14.7 & 19.9 & 5.5 & 4.78 & 10.9 & 20.7 & 6.33 & 20.1\\
\(w_{[100]}\) & -- & -- & 2.07 & -- & -- & -- & -- & -- & -- & --\\
\(\mu_{[100]}\) & -- & -- & 8 & -- & -- & -- & -- & -- & -- & --\\
\(w_{[001]}\) & -- & 16.9 & 1.16 & 3.99 & 0.395 & 0.955 & -- & -- & -- & 3.33\\
\(\mu_{[001]}\) & -- & 8 & 8 & 8 & 16 & 0.1 & -- & -- & -- & 8\\
\end{longtable}}

{\scriptsize\setlength{\tabcolsep}{3pt}
\begin{longtable}{lrrrrrrrrr}
\caption{Parameters, trigonal crystals (2 of 3).}\\\hline
 & NaNO\(_{3}\) & tourmaline & Te & Se & berlinite & langasite & brucite & rhodochrosite & siderite\\\hline
\endfirsthead
\caption[]{Parameters, trigonal crystals (2 of 3), continued.}\\\hline
 & NaNO\(_{3}\) & tourmaline & Te & Se & berlinite & langasite & brucite & rhodochrosite & siderite\\\hline
\endhead
\hline\endfoot
\(w_1\) & 2.9e-5 & 1.3e-4 & 2.9e-5 & 2.4e-5 & 3.0e-5 & 1.4e-4 & 5.5e-5 & 1.2e-4 & 1.2e-4\\
\(w_2\) & 2.9e-5 & 1.3e-4 & 2.9e-5 & 2.4e-5 & 3.0e-5 & 1.4e-4 & 5.5e-5 & 1.2e-4 & 1.2e-4\\
\(w_3\) & 2.07 & 11.8 & 2.85e-5 & 0.902 & 3.0e-5 & 19.7 & 2.63 & 13.6 & 16.7\\
\(w_4\) & 3.7 & 23.3 & 1.2 & 1.35 & 3.3 & 27.2 & 8.3 & 22.6 & 21.6\\
\(w_{[100]}\) & -- & 1.84 & -- & -- & -- & -- & 15.3 & -- & --\\
\(\mu_{[100]}\) & -- & 8 & -- & -- & -- & -- & 8 & -- & --\\
\(w_{[001]}\) & 0.421 & 0.892 & -- & -- & -- & 7.45 & -- & 0.369 & 1.47\\
\(\mu_{[001]}\) & 16 & 8 & -- & -- & -- & 8 & -- & 8 & 0.1\\
\end{longtable}}

{\scriptsize\setlength{\tabcolsep}{3pt}
\begin{longtable}{lrrrrrrrrr}
\caption{Parameters, trigonal crystals (3 of 3).}\\\hline
 & alunite & portlandite & ettringite & eskolaite & phase D & akimotoite & dolomite & phenakite & ankerite\\\hline
\endfirsthead
\caption[]{Parameters, trigonal crystals (3 of 3), continued.}\\\hline
 & alunite & portlandite & ettringite & eskolaite & phase D & akimotoite & dolomite & phenakite & ankerite\\\hline
\endhead
\hline\endfoot
\(w_1\) & 7.1e-5 & 3.7e-5 & 2.8e-5 & 2.3e-4 & 1.6e-4 & 2.1e-4 & 9.9e-5 & 2.1e-4 & 9.2e-5\\
\(w_2\) & 7.1e-5 & 3.7e-5 & 2.8e-5 & 2.3e-4 & 1.6e-4 & 2.1e-4 & 9.9e-5 & 2.1e-4 & 9.2e-5\\
\(w_3\) & 2.17 & 0.75 & 4.4 & 19.9 & 11.6 & 14.2 & 11 & 21.9 & 11.7\\
\(w_4\) & 10.6 & 3.46 & 5.51 & 42.3 & 26.6 & 35.8 & 18.3 & 40.1 & 18.3\\
\(w_{[100]}\) & -- & 4.82 & -- & -- & 7.29 & 21.2 & 0.817 & 11.6 & --\\
\(\mu_{[100]}\) & -- & 16 & -- & -- & 8 & 8 & 8 & 8 & --\\
\(w_{[001]}\) & 0.226 & 0.635 & 1.37 & -- & 5.27 & 9.27 & 0.243 & -- & 1.54\\
\(\mu_{[001]}\) & 8 & 16 & 8 & -- & 8 & 8 & 8 & -- & 0.1\\
\end{longtable}}

{\scriptsize\setlength{\tabcolsep}{3pt}
\begin{longtable}{lrrrrrrr}
\caption{Parameters, tetragonal crystals (1 of 3).}\\\hline
 & rutile & TeO\(_{2}\) & Sn & zircon & stishovite & KDP & BaTiO\(_{3}\)\\\hline
\endfirsthead
\caption[]{Parameters, tetragonal crystals (1 of 3), continued.}\\\hline
 & rutile & TeO\(_{2}\) & Sn & zircon & stishovite & KDP & BaTiO\(_{3}\)\\\hline
\endhead
\hline\endfoot
\(w_1\) & 2.2e-4 & 4.6e-5 & 5.5e-5 & 2.3e-4 & 3.2e-4 & 3.2e-5 & 1.9e-4\\
\(w_2\) & 2.2e-4 & 4.6e-5 & 5.5e-5 & 2.3e-4 & 3.2e-4 & 3.2e-5 & 1.9e-4\\
\(w_3\) & 14 & 4.6e-5 & 9.6 & 25.7 & 14.7 & 3.66 & 27.5\\
\(w_4\) & 26.5 & 0.525 & 10.7 & 43.5 & 49.7 & 4.36 & 33.5\\
\(w_{[100]}\) & -- & -- & -- & -- & -- & 1.71 & --\\
\(\mu_{[100]}\) & -- & -- & -- & -- & -- & 32 & --\\
\(w_{[001]}\) & 5.23 & 0.225 & 0.975 & 13.1 & 2.24 & 0.337 & 0.0225\\
\(\mu_{[001]}\) & 16 & 128 & 16 & 8 & 8 & 32 & 16\\
\end{longtable}}

{\scriptsize\setlength{\tabcolsep}{3pt}
\begin{longtable}{lrrrrrrr}
\caption{Parameters, tetragonal crystals (2 of 3).}\\\hline
 & cassiterite & In & MgF\(_{2}\) & NiF\(_{2}\) & ZnF\(_{2}\) & CdGeAs\(_{2}\) & PETN\\\hline
\endfirsthead
\caption[]{Parameters, tetragonal crystals (2 of 3), continued.}\\\hline
 & cassiterite & In & MgF\(_{2}\) & NiF\(_{2}\) & ZnF\(_{2}\) & CdGeAs\(_{2}\) & PETN\\\hline
\endhead
\hline\endfoot
\(w_1\) & 2.2e-4 & 4.2e-5 & 1.0e-4 & 1.2e-4 & 1.1e-4 & 7.0e-5 & 1.0e-5\\
\(w_2\) & 2.2e-4 & 4.2e-5 & 1.0e-4 & 1.2e-4 & 1.1e-4 & 7.0e-5 & 1.0e-5\\
\(w_3\) & 19.9 & 9.01 & 7.73 & 14.2 & 13.5 & 7.77 & 1.14\\
\(w_4\) & 30.3 & 9.5 & 17.8 & 19.2 & 17.5 & 13.5 & 1.94\\
\(w_{[001]}\) & 2.81 & -- & 2.9 & -- & 1.97 & -- & --\\
\(\mu_{[001]}\) & 16 & -- & 8 & -- & 16 & -- & --\\
\(w_{[011]}\) & -- & -- & -- & -- & -- & -- & 0.635\\
\(\mu_{[011]}\) & -- & -- & -- & -- & -- & -- & 8\\
\end{longtable}}

{\scriptsize\setlength{\tabcolsep}{3pt}
\begin{longtable}{lrrrrrrr}
\caption{Parameters, tetragonal crystals (3 of 3).}\\\hline
 & CaWO\(_{4}\) & PbMoO\(_{4}\) & CaMoO\(_{4}\) & SrMoO\(_{4}\) & LiYF\(_{4}\) & LiGdF\(_{4}\) & NaBi(MoO\(_{4}\))\(_{2}\)\\\hline
\endfirsthead
\caption[]{Parameters, tetragonal crystals (3 of 3), continued.}\\\hline
 & CaWO\(_{4}\) & PbMoO\(_{4}\) & CaMoO\(_{4}\) & SrMoO\(_{4}\) & LiYF\(_{4}\) & LiGdF\(_{4}\) & NaBi(MoO\(_{4}\))\(_{2}\)\\\hline
\endhead
\hline\endfoot
\(w_1\) & 7.8e-5 & 7.3e-5 & 8.2e-5 & 7.3e-5 & 8.1e-5 & 8.1e-5 & 6.0e-5\\
\(w_2\) & 7.8e-5 & 7.3e-5 & 8.2e-5 & 7.3e-5 & 8.1e-5 & 8.1e-5 & 6.0e-5\\
\(w_3\) & 8.16 & 10.3 & 8.21 & 8.36 & 11.5 & 9.7 & 5.81\\
\(w_4\) & 11.7 & 12.8 & 15.4 & 14 & 13 & 11.5 & 11.1\\
\(w_{[100]}\) & -- & -- & -- & -- & 0.364 & -- & --\\
\(\mu_{[100]}\) & -- & -- & -- & -- & 32 & -- & --\\
\(w_{[001]}\) & 1.79 & 0.626 & 3.03 & 1.66 & 1.46 & 0.516 & 2.21\\
\(\mu_{[001]}\) & 16 & 16 & 8 & 8 & 32 & 32 & 8\\
\end{longtable}}

{\scriptsize\setlength{\tabcolsep}{3pt}
\begin{longtable}{lrrrrrrrr}
\caption{Parameters, orthorhombic crystals (1 of 3).}\\\hline
 & forsterite & \(\alpha\)-U & aragonite & olivine & topaz & orthoenstatite & andalusite & sillimanite\\\hline
\endfirsthead
\caption[]{Parameters, orthorhombic crystals (1 of 3), continued.}\\\hline
 & forsterite & \(\alpha\)-U & aragonite & olivine & topaz & orthoenstatite & andalusite & sillimanite\\\hline
\endhead
\hline\endfoot
\(w_1\) & 1.3e-4 & 1.1e-4 & 7.1e-5 & 1.3e-4 & 1.7e-4 & 1.1e-4 & 1.7e-4 & 1.8e-4\\
\(w_2\) & 1.3e-4 & 1.1e-4 & 7.1e-5 & 1.3e-4 & 1.7e-4 & 1.1e-4 & 1.7e-4 & 1.8e-4\\
\(w_3\) & 8.19 & 4.53 & 8.85 & 9.46 & 8.92 & 5.58 & 15.8 & 18.6\\
\(w_4\) & 21.3 & 17.6 & 13 & 21.8 & 27.1 & 17.2 & 28.4 & 31.4\\
\(w_{[100]}\) & 2.18 & -- & 2.64 & 2.58 & -- & -- & -- & --\\
\(\mu_{[100]}\) & 8 & -- & 8 & 8 & -- & -- & -- & --\\
\(w_{[010]}\) & 3.42 & -- & -- & 3.47 & 6.66 & -- & 3.84 & --\\
\(\mu_{[010]}\) & 8 & -- & -- & 8 & 8 & -- & 8 & --\\
\end{longtable}}

{\scriptsize\setlength{\tabcolsep}{3pt}
\begin{longtable}{lrrrrrrr}
\caption{Parameters, orthorhombic crystals (2 of 3).}\\\hline
 & cordierite & bridgmanite & natrolite & chrysoberyl & barite & celestite & fayalite\\\hline
\endfirsthead
\caption[]{Parameters, orthorhombic crystals (2 of 3), continued.}\\\hline
 & cordierite & bridgmanite & natrolite & chrysoberyl & barite & celestite & fayalite\\\hline
\endhead
\hline\endfoot
\(w_1\) & 1.3e-4 & 2.6e-4 & 5.1e-5 & 2.4e-4 & 5.9e-5 & 6.7e-5 & 1.4e-4\\
\(w_2\) & 1.3e-4 & 2.6e-4 & 5.1e-5 & 2.4e-4 & 5.9e-5 & 6.7e-5 & 1.4e-4\\
\(w_3\) & 15.7 & 9.86 & 5.1 & 10.3 & 8.04 & 8.15 & 20.2\\
\(w_4\) & 25.3 & 41.7 & 8.27 & 39 & 11.7 & 12.8 & 27.8\\
\(w_{[100]}\) & -- & -- & -- & -- & 0.0743 & -- & 3.12\\
\(\mu_{[100]}\) & -- & -- & -- & -- & 8 & -- & 8\\
\(w_{[010]}\) & -- & 12.6 & -- & 7.94 & 1.36 & 1.49 & 2.1\\
\(\mu_{[010]}\) & -- & 8 & -- & 8 & 8 & 8 & 8\\
\end{longtable}}

{\scriptsize\setlength{\tabcolsep}{3pt}
\begin{longtable}{lrrrrrrr}
\caption{Parameters, orthorhombic crystals (3 of 3).}\\\hline
 & tephroite & \(\delta\)-AlOOH & Co\(_{2}\)SiO\(_{4}\) & zoisite & lawsonite & DyScO\(_{3}\) & diaspore\\\hline
\endfirsthead
\caption[]{Parameters, orthorhombic crystals (3 of 3), continued.}\\\hline
 & tephroite & \(\delta\)-AlOOH & Co\(_{2}\)SiO\(_{4}\) & zoisite & lawsonite & DyScO\(_{3}\) & diaspore\\\hline
\endhead
\hline\endfoot
\(w_1\) & 1.3e-4 & 1.7e-4 & 1.5e-4 & 1.3e-4 & 1.3e-4 & 1.9e-4 & 1.6e-4\\
\(w_2\) & 1.3e-4 & 1.7e-4 & 1.5e-4 & 1.3e-4 & 1.3e-4 & 1.9e-4 & 1.6e-4\\
\(w_3\) & 16.2 & 3.12 & 19 & 15.6 & 14.6 & 21 & 6.05\\
\(w_4\) & 25 & 23.3 & 28.7 & 21.8 & 19.6 & 35.2 & 24.1\\
\(w_{[100]}\) & -- & -- & 1.73 & 0.0616 & 3.39 & -- & --\\
\(\mu_{[100]}\) & -- & -- & 8 & 8 & 16 & -- & --\\
\(w_{[010]}\) & 1.71 & 2.84 & 2.26 & 3.04 & 3.64 & 5.81 & 7.87\\
\(\mu_{[010]}\) & 8 & 8 & 8 & 8 & 16 & 8 & 8\\
\end{longtable}}

{\scriptsize\setlength{\tabcolsep}{3pt}
\begin{longtable}{lrrrrrrr}
\caption{Parameters, monoclinic crystals (1 of 2).}\\\hline
 & sanidine & orthoclase & diopside & amphibole & tremolite & glaucophane & jadeite\\\hline
\endfirsthead
\caption[]{Parameters, monoclinic crystals (1 of 2), continued.}\\\hline
 & sanidine & orthoclase & diopside & amphibole & tremolite & glaucophane & jadeite\\\hline
\endhead
\hline\endfoot
\(w_1\) & 6.3e-5 & 6.4e-5 & 1.2e-4 & 9.5e-5 & 9.1e-5 & 1.0e-4 & 1.4e-4\\
\(w_2\) & 6.3e-5 & 6.4e-5 & 1.2e-4 & 9.5e-5 & 9.1e-5 & 1.0e-4 & 1.4e-4\\
\(w_3\) & 4.34 & 3.38 & 9.08 & 6.72 & 6.12 & 7.2 & 9.24\\
\(w_4\) & 6.27 & 5.69 & 20.1 & 13.7 & 12.8 & 14.6 & 24.9\\
\(w_{[100]}\) & 0.185 & 0.236 & -- & -- & -- & -- & --\\
\(\mu_{[100]}\) & 32 & 32 & -- & -- & -- & -- & --\\
\(w_{[010]}\) & 1.02 & 1.22 & -- & -- & -- & -- & --\\
\(\mu_{[010]}\) & 32 & 32 & -- & -- & -- & -- & --\\
\end{longtable}}

{\scriptsize\setlength{\tabcolsep}{3pt}
\begin{longtable}{lrrrrrrr}
\caption{Parameters, monoclinic crystals (2 of 2).}\\\hline
 & omphacite & omphacite-Jd & hedenbergite & muscovite & Ga\(_{2}\)O\(_{3}\) & phase Egg & KY(WO\(_{4}\))\(_{2}\)\\\hline
\endfirsthead
\caption[]{Parameters, monoclinic crystals (2 of 2), continued.}\\\hline
 & omphacite & omphacite-Jd & hedenbergite & muscovite & Ga\(_{2}\)O\(_{3}\) & phase Egg & KY(WO\(_{4}\))\(_{2}\)\\\hline
\endhead
\hline\endfoot
\(w_1\) & 1.3e-4 & 1.3e-4 & 1.2e-4 & 6.8e-5 & 1.8e-4 & 1.8e-4 & 1.0e-4\\
\(w_2\) & 1.3e-4 & 1.3e-4 & 1.2e-4 & 6.8e-5 & 1.8e-4 & 1.8e-4 & 1.0e-4\\
\(w_3\) & 10.4 & 10.6 & 15.2 & 3.34 & 23 & 8.72 & 15\\
\(w_4\) & 21.5 & 23.2 & 22.6 & 4.54 & 29.7 & 19.3 & 16.1\\
\(w_{[100]}\) & -- & -- & -- & 0.519 & -- & -- & 0.319\\
\(\mu_{[100]}\) & -- & -- & -- & 62 & -- & -- & 64\\
\(w_{[001]}\) & -- & -- & -- & 0.128 & 1.13 & -- & --\\
\(\mu_{[001]}\) & -- & -- & -- & 64 & 16 & -- & --\\
\end{longtable}}

{\scriptsize\setlength{\tabcolsep}{3pt}
\begin{longtable}{lrrrrrrr}
\caption{Parameters, triclinic crystals.}\\\hline
 & albite & labradorite & anorthite & chalcanthite & oligoclase & andesine & bytownite\\\hline
\endfirsthead
\caption[]{Parameters, triclinic crystals, continued.}\\\hline
 & albite & labradorite & anorthite & chalcanthite & oligoclase & andesine & bytownite\\\hline
\endhead
\hline\endfoot
\(w_1\) & 6.4e-5 & 7.9e-5 & 8.9e-5 & 3.8e-5 & 6.9e-5 & 7.3e-5 & 8.2e-5\\
\(w_2\) & 6.4e-5 & 7.9e-5 & 8.9e-5 & 3.8e-5 & 6.9e-5 & 7.3e-5 & 8.2e-5\\
\(w_3\) & 5.44 & 9 & 11.4 & 5.95 & 6.9 & 6.65 & 10.8\\
\(w_4\) & 6.57 & 12.7 & 15.5 & 6.49 & 10.1 & 8.71 & 14.1\\
\(w_{[100]}\) & -- & -- & -- & 0.0214 & -- & -- & --\\
\(\mu_{[100]}\) & -- & -- & -- & 64 & -- & -- & --\\
\(w_{[010]}\) & 0.53 & 2.87 & 2.66 & -- & 1.67 & 1.26 & 1.68\\
\(\mu_{[010]}\) & 64 & 16 & 16 & -- & 16 & 32 & 16\\
\end{longtable}}


\begin{thebibliography}{10}

\bibitem{antman_2005}
S.~S. Antman.
\newblock {\em Nonlinear Problems of Elasticity}, volume 107 of {\em Applied
  Mathematical Sciences}.
\newblock Springer, New York, 2nd edition, 2005.

\bibitem{asaro_lubarda_2006}
R.~J. Asaro and V.~A. Lubarda.
\newblock {\em Mechanics of Solids and Materials}.
\newblock Cambridge University Press, Cambridge, 2006.

\bibitem{atkin_fox_1980}
R.~J. Atkin and N.~Fox.
\newblock {\em An Introduction to the Theory of Elasticity}.
\newblock Longman, London, 1980.

\bibitem{balazi_etal_2025}
L.~Balazi, T.~Neumeier, M.~A. Peter, and D.~Peterseim.
\newblock Neural network enhanced polyconvexification of isotropic energy
  densities in computational mechanics, 2025.

\bibitem{ball_1976}
J.~M. Ball.
\newblock Convexity conditions and existence theorems in nonlinear elasticity.
\newblock {\em Archive for Rational Mechanics and Analysis}, 63:337--403, 1976.

\bibitem{balzani_etal_2006}
D.~Balzani, P.~Neff, J.~Schr{\"o}der, and G.~A. Holzapfel.
\newblock A polyconvex framework for soft biological tissues. adjustment to
  experimental data.
\newblock {\em International Journal of Solids and Structures},
  43(20):6052--6070, 2006.

\bibitem{chen_guilleminot_2022}
P.~Chen and J.~Guilleminot.
\newblock Polyconvex neural networks for hyperelastic constitutive models: A
  rectification approach.
\newblock {\em Mechanics Research Communications}, 125:103993, 2022.

\bibitem{ciarlet_1988}
P.~G. Ciarlet.
\newblock {\em Mathematical Elasticity, Volume I: Three-Dimensional
  Elasticity}, volume~20 of {\em Studies in Mathematics and its Applications}.
\newblock North-Holland, Amsterdam, 1988.

\bibitem{dacorogna_2008}
B.~Dacorogna.
\newblock {\em Direct Methods in the Calculus of Variations}, volume~78 of {\em
  Applied Mathematical Sciences}.
\newblock Springer, New York, 2nd edition, 2008.

\bibitem{geuken_etal_2025}
G.-L. Geuken, P.~Kurzeja, D.~Wiedemann, and J.~Mosler.
\newblock A novel neural network for isotropic polyconvex hyperelasticity
  satisfying the universal approximation theorem.
\newblock {\em Journal of the Mechanics and Physics of Solids}, 203:106209,
  2025.

\bibitem{holzapfel_2000}
G.~A. Holzapfel.
\newblock {\em Nonlinear Solid Mechanics: A Continuum Approach for
  Engineering}.
\newblock John Wiley \& Sons, Chichester, 2000.

\bibitem{holzapfel_gasser_ogden_2000}
G.~A. Holzapfel, T.~C. Gasser, and R.~W. Ogden.
\newblock A new constitutive framework for arterial wall mechanics and a
  comparative study of material models.
\newblock {\em Journal of Elasticity}, 61(1--3):1--48, 2000.

\bibitem{huangfu_hall_2018}
Q.~Huangfu and J.~A.~J. Hall.
\newblock Parallelizing the dual revised simplex method.
\newblock {\em Mathematical Programming Computation}, 10(1):119--142, 2018.

\bibitem{kalidindi_etal_1992}
S.~R. Kalidindi, C.~A. Bronkhorst, and L.~Anand.
\newblock Crystallographic texture evolution in bulk deformation processing of
  {FCC} metals.
\newblock {\em Journal of the Mechanics and Physics of Solids}, 40(3):537--569,
  1992.

\bibitem{kambouchev_fernandez_radovitzky_2007}
N.~Kambouchev, J.~Fernandez, and R.~Radovitzky.
\newblock A polyconvex model for materials with cubic symmetry.
\newblock {\em Modelling and Simulation in Materials Science and Engineering},
  15(5):451, 2007.

\bibitem{klein_etal_2022}
D.~K. Klein, M.~Fern{\'a}ndez, R.~J. Martin, P.~Neff, and O.~Weeger.
\newblock Polyconvex anisotropic hyperelasticity with neural networks.
\newblock {\em Journal of the Mechanics and Physics of Solids}, 159:104703,
  2022.

\bibitem{klein_etal_2026_advances}
D.~K. Klein, K.~A. Kalina, R.~Ortigosa, J.~Mart{\'\i}nez-Frutos,
  M.~K{\"a}stner, and O.~Weeger.
\newblock Advances in polyconvex anisotropic hyperelasticity, 2026.

\bibitem{klein_etal_2023}
D.~K. Klein, F.~J. Roth, I.~Valizadeh, and O.~Weeger.
\newblock Parametrized polyconvex hyperelasticity with physics-augmented neural
  networks.
\newblock {\em Data-Centric Engineering}, 4:e25, 2023.

\bibitem{linden_etal_2023}
L.~Linden, D.~K. Klein, K.~A. Kalina, J.~Brummund, O.~Weeger, and
  M.~K{\"a}stner.
\newblock Neural networks meet hyperelasticity: A guide to enforcing physics.
\newblock {\em Journal of the Mechanics and Physics of Solids}, 179:105363,
  2023.

\bibitem{linka_kuhl_2023}
K.~Linka and E.~Kuhl.
\newblock A new family of constitutive artificial neural networks towards
  automated model discovery.
\newblock {\em Computer Methods in Applied Mechanics and Engineering},
  403:115731, 2023.

\bibitem{liu_etal_2022}
B.~Liu, N.~Kovachki, Z.~Li, K.~Azizzadenesheli, A.~Anandkumar, A.~M. Stuart,
  and K.~Bhattacharya.
\newblock A learning-based multiscale method and its application to inelastic
  impact problems.
\newblock {\em Journal of the Mechanics and Physics of Solids}, 158:104668,
  2022.

\bibitem{roters_etal_2010_book}
F.~Roters, P.~Eisenlohr, T.~R. Bieler, and D.~Raabe.
\newblock {\em Crystal Plasticity Finite Element Methods: in Materials Science
  and Engineering}.
\newblock Wiley-VCH, Weinheim, 2010.

\bibitem{schroder_neff_2003}
J.~Schr{\"o}der and P.~Neff.
\newblock Invariant formulation of hyperelastic transverse isotropy based on
  polyconvex free energy functions.
\newblock {\em International Journal of Solids and Structures}, 40(2):401--445,
  2003.

\bibitem{schroder_neff_2010}
J.~Schr{\"o}der and P.~Neff, editors.
\newblock {\em Poly-, Quasi- and Rank-One Convexity in Applied Mechanics},
  volume 516 of {\em CISM International Centre for Mechanical Sciences}.
\newblock Springer, Vienna, 2010.

\bibitem{schroder_neff_ebbing_2008}
J.~Schr{\"o}der, P.~Neff, and V.~Ebbing.
\newblock Anisotropic polyconvex energies on the basis of crystallographic
  motivated structural tensors.
\newblock {\em Journal of the Mechanics and Physics of Solids},
  56(12):3486--3506, 2008.

\bibitem{schroder_neff_ebbing_2010}
J.~Schr{\"o}der, P.~Neff, and V.~Ebbing.
\newblock Polyconvex energies for trigonal, tetragonal and cubic symmetry
  groups.
\newblock In K.~Hackl, editor, {\em IUTAM Symposium on Variational Concepts
  with Applications to the Mechanics of Materials}, pages 221--232. Springer,
  Dordrecht, 2010.

\bibitem{steigmann_2017}
D.~J. Steigmann.
\newblock {\em Finite Elasticity Theory}.
\newblock Oxford University Press, Oxford, 2017.

\bibitem{thakolkaran_etal_2022}
P.~Thakolkaran, A.~Joshi, Y.~Zheng, M.~Flaschel, L.~De~Lorenzis, and S.~Kumar.
\newblock {NN-EUCLID}: Deep-learning hyperelasticity without stress data.
\newblock {\em Journal of the Mechanics and Physics of Solids}, 169:105076,
  2022.

\end{thebibliography}

\begin{thebibliography}{999}
\small
\bibitem{Epstein1965} S. G. Epstein, O. N. Carlson, The elastic constants of nickel-copper alloy single crystals, Acta Metall. \textbf{13}, 487-491 (1965), \href{https://doi.org/10.1016/0001-6160(65)90098-2}{\nolinkurl{doi:10.1016/0001-6160(65)90098-2}}.
\bibitem{OvertonGaffney1955} W. C. Overton Jr., J. Gaffney, Temperature variation of the elastic constants of cubic elements. I. Copper, Phys. Rev. \textbf{98}, 969-977 (1955), \href{https://doi.org/10.1103/PhysRev.98.969}{\nolinkurl{doi:10.1103/PhysRev.98.969}}.
\bibitem{Thomas1968} J. F. Thomas Jr, Third-order elastic constants of aluminum, Phys. Rev. \textbf{175}, 955-962 (1968), \href{https://doi.org/10.1103/PhysRev.175.955}{\nolinkurl{doi:10.1103/PhysRev.175.955}}.
\bibitem{Lowrie1967} R. Lowrie, A. M. Gonas, Single-crystal elastic properties of tungsten from 24 C to 1800 C, J. Appl. Phys. \textbf{38}, 4505-4509 (1967), \href{https://doi.org/10.1063/1.1709158}{\nolinkurl{doi:10.1063/1.1709158}}.
\bibitem{McSkimin1964} H. J. McSkimin, P. Andreatch Jr, Elastic moduli of silicon vs hydrostatic pressure at 25.0 C and -195.8 C, J. Appl. Phys. \textbf{35}, 2161-2165 (1964), \href{https://doi.org/10.1063/1.1702809}{\nolinkurl{doi:10.1063/1.1702809}}.
\bibitem{Bolef1963} D. I. Bolef, J. de Klerk, Anomalies in the elastic constants and thermal expansion of chromium single crystals, Phys. Rev. \textbf{129}, 1063-1067 (1963), \href{https://doi.org/10.1103/PhysRev.129.1063}{\nolinkurl{doi:10.1103/PhysRev.129.1063}}.
\bibitem{Lewis1967} J. T. Lewis, A. Lehoczky, C. V. Briscoe, Elastic constants of the alkali halides at 4.2 K, Phys. Rev. \textbf{161}, 877-887 (1967), \href{https://doi.org/10.1103/PhysRev.161.877}{\nolinkurl{doi:10.1103/PhysRev.161.877}}.
\bibitem{Yoneda1990} A. Yoneda, Pressure derivatives of elastic constants of single crystal MgO and MgAl2O4, J. Phys. Earth \textbf{38}, 19-55 (1990), \href{https://doi.org/10.4294/jpe1952.38.19}{\nolinkurl{doi:10.4294/jpe1952.38.19}}.
\bibitem{Chang1966} Y. A. Chang, L. Himmel, Temperature dependence of the elastic constants of Cu, Ag, and Au above room temperature, J. Appl. Phys. \textbf{37}, 3567-3572 (1966), \href{https://doi.org/10.1063/1.1708903}{\nolinkurl{doi:10.1063/1.1708903}}.
\bibitem{Rayne1961} J. A. Rayne, B. S. Chandrasekhar, Elastic constants of iron from 4.2 to 300 K, Phys. Rev. \textbf{122}, 1714-1716 (1961), \href{https://doi.org/10.1103/PhysRev.122.1714}{\nolinkurl{doi:10.1103/PhysRev.122.1714}}.
\bibitem{Bolef1961} D. I. Bolef, Elastic constants of single crystals of the bcc transition elements V, Nb, and Ta, J. Appl. Phys. \textbf{32}, 100-105 (1961), \href{https://doi.org/10.1063/1.1735933}{\nolinkurl{doi:10.1063/1.1735933}}.
\bibitem{Featherston1963} F. H. Featherston, J. R. Neighbours, Elastic constants of tantalum, tungsten, and molybdenum, Phys. Rev. \textbf{130}, 1324-1333 (1963), \href{https://doi.org/10.1103/PhysRev.130.1324}{\nolinkurl{doi:10.1103/PhysRev.130.1324}}.
\bibitem{Dickinson1967} J. M. Dickinson, P. E. Armstrong, Temperature dependence of the elastic constants of molybdenum, J. Appl. Phys. \textbf{38}, 602-606 (1967), \href{https://doi.org/10.1063/1.1709381}{\nolinkurl{doi:10.1063/1.1709381}}.
\bibitem{Kamada2019} S. Kamada, H. Fukui, A. Yoneda, H. Gomi, F. Maeda, S. Tsutsui, H. Uchiyama, N. Hirao, D. Ishikawa, A. Q. R. Baron, Elastic constants of single-crystal Pt measured up to 20 GPa based on inelastic X-ray scattering: Implication for the establishment of an equation of state, C. R. Geoscience \textbf{351}, 236-242 (2019), \href{https://doi.org/10.1016/j.crte.2018.11.003}{\nolinkurl{doi:10.1016/j.crte.2018.11.003}}.
\bibitem{McSkimin1953} H. J. McSkimin, Measurement of elastic constants at low temperatures by means of ultrasonic waves - data for silicon and germanium single crystals, and for fused silica, J. Appl. Phys. \textbf{24}, 988-997 (1953), \href{https://doi.org/10.1063/1.1721449}{\nolinkurl{doi:10.1063/1.1721449}}.
\bibitem{McSkimin1972} H. J. McSkimin, P. Andreatch Jr., P. Glynn, The elastic stiffness moduli of diamond, J. Appl. Phys. \textbf{43}, 985-987 (1972), \href{https://doi.org/10.1063/1.1661318}{\nolinkurl{doi:10.1063/1.1661318}}.
\bibitem{McSkimin1967} H. J. McSkimin, A. Jayaraman, P. Andreatch Jr, Elastic moduli of GaAs at moderate pressures and the evaluation of compression to 250 kbar, J. Appl. Phys. \textbf{38}, 2362-2364 (1967), \href{https://doi.org/10.1063/1.1709884}{\nolinkurl{doi:10.1063/1.1709884}}.
\bibitem{Briscoe1957} C. V. Briscoe, C. F. Squire, Elastic constants of LiF from 4.2 K to 300 K by ultrasonic methods, Phys. Rev. \textbf{106}, 1175-1177 (1957), \href{https://doi.org/10.1103/PhysRev.106.1175}{\nolinkurl{doi:10.1103/PhysRev.106.1175}}.
\bibitem{Wachtman1963} J. B. Wachtman Jr., M. L. Wheat, S. Marzullo, A method for determining the elastic constants of a cubic crystal from velocity measurements in a single arbitrary direction; application to SrTiO3, J. Res. Natl. Bur. Stand. A \textbf{67A}, 193-204 (1963), \href{https://doi.org/10.6028/jres.067a.018}{\nolinkurl{doi:10.6028/jres.067a.018}}.
\bibitem{ONeill1991} B. O'Neill, J. D. Bass, G. R. Rossman, C. A. Geiger, K. Langer, Elastic properties of pyrope, Phys. Chem. Minerals \textbf{17}, 617-621 (1991), \href{https://doi.org/10.1007/BF00203841}{\nolinkurl{doi:10.1007/BF00203841}}.
\bibitem{Wachtman1965} J. B. Wachtman, M. L. Wheat, H. J. Anderson, J. L. Bates, Elastic constants of single crystal UO2 at 25 C, J. Nucl. Mater. \textbf{16}, 39-41 (1965), \href{https://doi.org/10.1016/0022-3115(65)90089-9}{\nolinkurl{doi:10.1016/0022-3115(65)90089-9}}.
\bibitem{Chang1966TiC} R. Chang, L. J. Graham, Low-temperature elastic properties of ZrC and TiC, J. Appl. Phys. \textbf{37}, 3778-3783 (1966), \href{https://doi.org/10.1063/1.1707923}{\nolinkurl{doi:10.1063/1.1707923}}.
\bibitem{Berlincourt1963} D. Berlincourt, H. Jaffe, L. R. Shiozawa, Electroelastic properties of the sulfides, selenides, and tellurides of zinc and cadmium, Phys. Rev. \textbf{129}, 1009-1017 (1963), \href{https://doi.org/10.1103/PhysRev.129.1009}{\nolinkurl{doi:10.1103/PhysRev.129.1009}}.
\bibitem{Waldorf1962} D. L. Waldorf, G. A. Alers, Low-temperature elastic moduli of lead, J. Appl. Phys. \textbf{33}, 3266-3269 (1962), \href{https://doi.org/10.1063/1.1931149}{\nolinkurl{doi:10.1063/1.1931149}}.
\bibitem{Felice1977} R. A. Felice, J. Trivisonno, D. E. Schuele, Temperature and pressure dependence of the single-crystal elastic constants of 6Li and natural lithium, Phys. Rev. B \textbf{16}, 5173-5184 (1977), \href{https://doi.org/10.1103/PhysRevB.16.5173}{\nolinkurl{doi:10.1103/PhysRevB.16.5173}}.
\bibitem{Rayne1960} J. A. Rayne, Elastic Constants of Palladium from 4.2-300 K, Phys. Rev. \textbf{118}, 1545-1549 (1960), \href{https://doi.org/10.1103/PhysRev.118.1545}{\nolinkurl{doi:10.1103/PhysRev.118.1545}}.
\bibitem{Walker1981} E. Walker, J. Ashkenazi, M. Dacorogna, Elastic moduli of rhodium: Correct prediction by a new theoretical method, Phys. Rev. B \textbf{24}, 2254-2256 (1981), \href{https://doi.org/10.1103/PhysRevB.24.2254}{\nolinkurl{doi:10.1103/PhysRevB.24.2254}}.
\bibitem{MacFarlane1966} R. E. MacFarlane, J. A. Rayne, C. K. Jones, Temperature dependence of elastic moduli of iridium, Phys. Lett. \textbf{20}, 234-235 (1966), \href{https://doi.org/10.1016/0031-9163(66)90340-4}{\nolinkurl{doi:10.1016/0031-9163(66)90340-4}}.
\bibitem{Kayser1981} F. X. Kayser, C. Stassis, The elastic constants of Ni3Al at 0 and 23.5 C, Phys. Status Solidi (a) \textbf{64}, 335-342 (1981), \href{https://doi.org/10.1002/pssa.2210640136}{\nolinkurl{doi:10.1002/pssa.2210640136}}.
\bibitem{Epishin2021} A. Epishin, B. Fedelich, M. Finn, G. Kuenecke, B. Rehmer, G. Nolze, C. Leistner, N. Petrushin, I. Svetlov, Investigation of Elastic Properties of the Single-Crystal Nickel-Base Superalloy CMSX-4 in the Temperature Interval between Room Temperature and 1300 C, Crystals \textbf{11}, 152 (2021), \href{https://doi.org/10.3390/cryst11020152}{\nolinkurl{doi:10.3390/cryst11020152}}.
\bibitem{Yasuda1992} H. Yasuda, T. Takasugi, M. Koiwa, Elasticity of Ni-based L12-type intermetallic compounds, Acta Metall. Mater. \textbf{40}, 381-387 (1992), \href{https://doi.org/10.1016/0956-7151(92)90312-3}{\nolinkurl{doi:10.1016/0956-7151(92)90312-3}}.
\bibitem{Lazarus1949} D. Lazarus, The Variation of the Adiabatic Elastic Constants of KCl, NaCl, CuZn, Cu, and Al with Pressure to 10,000 Bars, Phys. Rev. \textbf{76}, 545-553 (1949), \href{https://doi.org/10.1103/PhysRev.76.545}{\nolinkurl{doi:10.1103/PhysRev.76.545}}.
\bibitem{Rayne1958} J. A. Rayne, Elastic Constants of alpha-Brasses: Room-Temperature Variation with Solute Concentration, Phys. Rev. \textbf{112}, 1125-1130 (1958), \href{https://doi.org/10.1103/PhysRev.112.1125}{\nolinkurl{doi:10.1103/PhysRev.112.1125}}.
\bibitem{Siegel1940} S. Siegel, The Variation of the Principal Elastic Moduli of Cu3Au with Temperature, Phys. Rev. \textbf{57}, 537-545 (1940), \href{https://doi.org/10.1103/PhysRev.57.537}{\nolinkurl{doi:10.1103/PhysRev.57.537}}.
\bibitem{Teklu2004} A. Teklu, H. Ledbetter, S. Kim, L. A. Boatner, M. McGuire, V. Keppens, Single-Crystal Elastic Constants of Fe-15Ni-15Cr Alloy, Metall. Mater. Trans. A \textbf{35}, 3149-3154 (2004), \href{https://doi.org/10.1007/s11661-004-0059-y}{\nolinkurl{doi:10.1007/s11661-004-0059-y}}.
\bibitem{Martinson1969} R. H. Martinson, Variation of the Elastic Constants of Sodium with Temperature and Pressure, Phys. Rev. \textbf{178}, 902-913 (1969), \href{https://doi.org/10.1103/PhysRev.178.902}{\nolinkurl{doi:10.1103/PhysRev.178.902}}.
\bibitem{Sumino1980} Y. Sumino, M. Kumazawa, O. Nishizawa, W. Pluschkell, The elastic constants of single crystal Fe1-xO, MnO and CoO, and the elasticity of stoichiometric magnesiowustite, J. Phys. Earth \textbf{28}, 475-495 (1980), \href{https://doi.org/10.4294/jpe1952.28.475}{\nolinkurl{doi:10.4294/jpe1952.28.475}}.
\bibitem{HoRuoff1967} P. S. Ho, A. L. Ruoff, Pressure Dependence of the Elastic Constants and an Experimental Equation of State for CaF2, Phys. Rev. \textbf{161}, 864-869 (1967), \href{https://doi.org/10.1103/PhysRev.161.864}{\nolinkurl{doi:10.1103/PhysRev.161.864}}.
\bibitem{Alterovitz1970} S. Alterovitz, D. Gerlich, Third-Order Elastic Moduli of Strontium Fluoride, Phys. Rev. B \textbf{1}, 2718-2723 (1970), \href{https://doi.org/10.1103/PhysRevB.1.2718}{\nolinkurl{doi:10.1103/PhysRevB.1.2718}}.
\bibitem{Gerlich1964BaF2} D. Gerlich, Elastic Constants of Barium Fluoride Between 4.2 and 300 K, Phys. Rev. \textbf{135}, A1331-A1333 (1964), \href{https://doi.org/10.1103/PhysRev.135.A1331}{\nolinkurl{doi:10.1103/PhysRev.135.A1331}}.
\bibitem{NorwoodBriscoe1958} M. H. Norwood, C. V. Briscoe, Elastic Constants of Potassium Iodide and Potassium Chloride, Phys. Rev. \textbf{112}, 45-48 (1958), \href{https://doi.org/10.1103/PhysRev.112.45}{\nolinkurl{doi:10.1103/PhysRev.112.45}}.
\bibitem{ChangBarsch1967} Z. P. Chang, G. R. Barsch, Nonlinear Pressure Dependence of Elastic Constants and Fourth-Order Elastic Constants of Cesium Halides, Phys. Rev. Lett. \textbf{19}, 1381-1382 (1967), \href{https://doi.org/10.1103/PhysRevLett.19.1381}{\nolinkurl{doi:10.1103/PhysRevLett.19.1381}}.
\bibitem{Hidshaw1967} W. Hidshaw, J. T. Lewis, C. V. Briscoe, Elastic Constants of Silver Chloride from 4.2 to 300 K, Phys. Rev. \textbf{163}, 876-881 (1967), \href{https://doi.org/10.1103/PhysRev.163.876}{\nolinkurl{doi:10.1103/PhysRev.163.876}}.
\bibitem{Slutsky1959} L. J. Slutsky, C. W. Garland, Elastic Constants of Indium Antimonide from 4.2 K to 300 K, Phys. Rev. \textbf{113}, 167-169 (1959), \href{https://doi.org/10.1103/PhysRev.113.167}{\nolinkurl{doi:10.1103/PhysRev.113.167}}.
\bibitem{Boyle1975} W. F. Boyle, R. J. Sladek, Elastic constants and lattice anharmonicity of GaSb and GaP from ultrasonic-velocity measurements between 4.2 and 300 K, Phys. Rev. B \textbf{11}, 2933-2940 (1975), \href{https://doi.org/10.1103/PhysRevB.11.2933}{\nolinkurl{doi:10.1103/PhysRevB.11.2933}}.
\bibitem{Greenough1973} R. D. Greenough, S. B. Palmer, The elastic constants and thermal expansion of single-crystal CdTe, J. Phys. D: Appl. Phys. \textbf{6}, 587-592 (1973), \href{https://doi.org/10.1088/0022-3727/6/5/315}{\nolinkurl{doi:10.1088/0022-3727/6/5/315}}.
\bibitem{AndersonBrotzen1982} C. E. Anderson, F. R. Brotzen, Elastic constants of tantalum-tungsten alloys, J. Appl. Phys. \textbf{53}, 292-297 (1982), \href{https://doi.org/10.1063/1.329929}{\nolinkurl{doi:10.1063/1.329929}}.
\bibitem{Yasuda1991} H. Yasuda, T. Takasugi, M. Koiwa, Elastic constants of Co3Ti and CoTi intermetallic compounds, Mater. Trans. JIM \textbf{32}, 48-51 (1991), \href{https://doi.org/10.2320/matertrans1989.32.48}{\nolinkurl{doi:10.2320/matertrans1989.32.48}}.
\bibitem{Balodhi2020} A. Balodhi, K. Chang, K. T. Stevens, S. K. Chakrapani, S. M. Ennaceur, A. Migliori, A. Zevalkink, Determination of single crystal elastic moduli of KTb3F10 by resonant ultrasound spectroscopy, J. Appl. Phys. \textbf{128}, 165104 (2020), \href{https://doi.org/10.1063/5.0024723}{\nolinkurl{doi:10.1063/5.0024723}}.
\bibitem{Khanolkar2023} A. Khanolkar, Y. Wang, C. A. Dennett, Z. Hua, J. M. Mann, M. Khafizov, D. H. Hurley, Temperature-dependent elastic constants of thorium dioxide probed using time-domain Brillouin scattering, J. Appl. Phys. \textbf{133}, 195101 (2023), \href{https://doi.org/10.1063/5.0148866}{\nolinkurl{doi:10.1063/5.0148866}}.
\bibitem{Hanson1974} R. C. Hanson, K. Helliwell, C. Schwab, Anharmonicity in CuCl - elastic, dielectric, and piezoelectric constants, Phys. Rev. B \textbf{9}, 2649-2654 (1974), \href{https://doi.org/10.1103/PhysRevB.9.2649}{\nolinkurl{doi:10.1103/PhysRevB.9.2649}}.
\bibitem{Simmons1963} G. Simmons, F. Birch, Elastic constants of pyrite, J. Appl. Phys. \textbf{34}, 2736-2738 (1963), \href{https://doi.org/10.1063/1.1729801}{\nolinkurl{doi:10.1063/1.1729801}}.
\bibitem{Mason1946} W. P. Mason, Elastic, piezoelectric, and dielectric properties of sodium chlorate and sodium bromate, Phys. Rev. \textbf{70}, 529-537 (1946), \href{https://doi.org/10.1103/PhysRev.70.529}{\nolinkurl{doi:10.1103/PhysRev.70.529}}.
\bibitem{Palko2001} J. W. Palko, W. M. Kriven, S. V. Sinogeikin, J. D. Bass, A. Sayir, Elastic constants of yttria (Y2O3) monocrystals to high temperatures, J. Appl. Phys. \textbf{89}, 7791-7796 (2001), \href{https://doi.org/10.1063/1.1369395}{\nolinkurl{doi:10.1063/1.1369395}}.
\bibitem{Haussuehl2020} E. Haussühl, H. J. Reichmann, J. Schreuer, A. Friedrich, C. Hirschle, L. Bayarjargal, B. Winkler, I. Alencar, L. Wiehl, S. Ganschow, Elastic properties of single crystal Bi12SiO20 as a function of pressure and temperature and acoustic attenuation effects in Bi12MO20 (M = Si, Ge and Ti), Mater. Res. Express \textbf{7}, 025701 (2020), \href{https://doi.org/10.1088/2053-1591/ab6ad6}{\nolinkurl{doi:10.1088/2053-1591/ab6ad6}}.
\bibitem{Petrova2010} A. E. Petrova, V. N. Krasnorussky, A. A. Shikov, W. M. Yuhasz, T. A. Lograsso, J. C. Lashley, S. M. Stishov, Elastic, thermodynamic, and electronic properties of MnSi, FeSi, and CoSi, Phys. Rev. B \textbf{82}, 155124 (2010), \href{https://doi.org/10.1103/PhysRevB.82.155124}{\nolinkurl{doi:10.1103/PhysRevB.82.155124}}.
\bibitem{Drymiotis2004} F. R. Drymiotis, H. Ledbetter, J. B. Betts, T. Kimura, J. C. Lashley, A. Migliori, A. P. Ramirez, G. R. Kowach, J. Van Duijn, Monocrystal elastic constants of the negative-thermal-expansion compound zirconium tungstate (ZrW2O8), Phys. Rev. Lett. \textbf{93}, 025502 (2004), \href{https://doi.org/10.1103/PhysRevLett.93.025502}{\nolinkurl{doi:10.1103/PhysRevLett.93.025502}}.
\bibitem{SlobodnikSethares1972} A. J. Slobodnik Jr., J. C. Sethares, Elastic, piezoelectric, and dielectric constants of Bi12GeO20, J. Appl. Phys. \textbf{43}, 247-248 (1972), \href{https://doi.org/10.1063/1.1660823}{\nolinkurl{doi:10.1063/1.1660823}}.
\bibitem{Sharif2000} A. A. Sharif, F. Chu, A. Misra, T. E. Mitchell, J. J. Petrovic, Elastic constants of erbia single crystals, J. Am. Ceram. Soc. \textbf{83}, 2246-2250 (2000), \href{https://doi.org/10.1111/j.1151-2916.2000.tb01542.x}{\nolinkurl{doi:10.1111/j.1151-2916.2000.tb01542.x}}.
\bibitem{ErosSmith1961} S. Eros, C. S. Smith, Low-temperature elastic constants of magnesium alloys, Acta Metall. \textbf{9}, 14-22 (1961), \href{https://doi.org/10.1016/0001-6160(61)90033-5}{\nolinkurl{doi:10.1016/0001-6160(61)90033-5}}.
\bibitem{FisherRenken1964} E. S. Fisher, C. J. Renken, Single-Crystal Elastic Moduli and the hcp -> bcc Transformation in Ti, Zr, and Hf, Phys. Rev. \textbf{135}, A482-A494 (1964), \href{https://doi.org/10.1103/PhysRev.135.A482}{\nolinkurl{doi:10.1103/PhysRev.135.A482}}.
\bibitem{AlersNeighbours1958} G. A. Alers, J. R. Neighbours, The elastic constants of zinc between 4.2 and 670 K, J. Phys. Chem. Solids \textbf{7}, 58-64 (1958), \href{https://doi.org/10.1016/0022-3697(58)90180-x}{\nolinkurl{doi:10.1016/0022-3697(58)90180-x}}.
\bibitem{ChangHimmel1966Cd} Y. A. Chang, L. Himmel, Elastic Constants of Cadmium from 300 to 575 K, J. Appl. Phys. \textbf{37}, 3787-3790 (1966), \href{https://doi.org/10.1063/1.1707925}{\nolinkurl{doi:10.1063/1.1707925}}.
\bibitem{Migliori2004} A. Migliori, H. Ledbetter, D. J. Thoma, T. W. Darling, Beryllium's monocrystal and polycrystal elastic constants, J. Appl. Phys. \textbf{95}, 2436-2440 (2004), \href{https://doi.org/10.1063/1.1644633}{\nolinkurl{doi:10.1063/1.1644633}}.
\bibitem{McSkimin1955} H. J. McSkimin, Measurement of the Elastic Constants of Single Crystal Cobalt, J. Appl. Phys. \textbf{26}, 406-409 (1955), \href{https://doi.org/10.1063/1.1722007}{\nolinkurl{doi:10.1063/1.1722007}}.
\bibitem{ShepardSmith1965} M. L. Shepard, J. F. Smith, Elastic Constants of Rhenium Single Crystals in the Temperature Range 4.2-298 K, J. Appl. Phys. \textbf{36}, 1447-1450 (1965), \href{https://doi.org/10.1063/1.1714327}{\nolinkurl{doi:10.1063/1.1714327}}.
\bibitem{Palmer1974} S. B. Palmer, E. W. Lee, M. N. Islam, The elastic constants of gadolinium, terbium and erbium, Proc. R. Soc. Lond. A \textbf{338}, 341-357 (1974), \href{https://doi.org/10.1098/rspa.1974.0090}{\nolinkurl{doi:10.1098/rspa.1974.0090}}.
\bibitem{Leisure1993} R. G. Leisure, R. B. Schwarz, A. Migliori, M. Lei, Room-temperature elastic constants of Sc and ScD0.18, Phys. Rev. B \textbf{48}, 1276-1279 (1993), \href{https://doi.org/10.1103/PhysRevB.48.1276}{\nolinkurl{doi:10.1103/PhysRevB.48.1276}}.
\bibitem{Ferris1963} R. W. Ferris, M. L. Shepard, J. F. Smith, Elastic Constants of Thallium Single Crystals in the Temperature Range 4.2-300 K, J. Appl. Phys. \textbf{34}, 768-770 (1963), \href{https://doi.org/10.1063/1.1729531}{\nolinkurl{doi:10.1063/1.1729531}}.
\bibitem{Bateman1962} T. B. Bateman, Elastic Moduli of Single-Crystal Zinc Oxide, J. Appl. Phys. \textbf{33}, 3309-3312 (1962), \href{https://doi.org/10.1063/1.1931160}{\nolinkurl{doi:10.1063/1.1931160}}.
\bibitem{Cline1967} C. F. Cline, H. L. Dunegan, G. W. Henderson, Elastic constants of hexagonal BeO, ZnS, and CdSe, J. Appl. Phys. \textbf{38}, 1944-1948 (1967), \href{https://doi.org/10.1063/1.1709787}{\nolinkurl{doi:10.1063/1.1709787}}.
\bibitem{McNeil1993} L. E. McNeil, M. Grimsditch, R. H. French, Vibrational Spectroscopy of Aluminum Nitride, J. Am. Ceram. Soc. \textbf{76}, 1132-1136 (1993), \href{https://doi.org/10.1111/j.1151-2916.1993.tb03730.x}{\nolinkurl{doi:10.1111/j.1151-2916.1993.tb03730.x}}.
\bibitem{Polian1996} A. Polian, M. Grimsditch, I. Grzegory, Elastic constants of gallium nitride, J. Appl. Phys. \textbf{79}, 3343-3344 (1996), \href{https://doi.org/10.1063/1.361236}{\nolinkurl{doi:10.1063/1.361236}}.
\bibitem{Bosak2007} A. Bosak, M. Krisch, M. Mohr, J. Maultzsch, C. Thomsen, Elasticity of single-crystalline graphite: Inelastic x-ray scattering study, Phys. Rev. B \textbf{75}, 153408 (2007), \href{https://doi.org/10.1103/PhysRevB.75.153408}{\nolinkurl{doi:10.1103/PhysRevB.75.153408}}.
\bibitem{Gammon1983} P. H. Gammon, H. Kiefte, M. J. Clouter, W. W. Denner, Elastic Constants of Artificial and Natural Ice Samples by Brillouin Spectroscopy, J. Glaciol. \textbf{29}, 433-460 (1983), \href{https://doi.org/10.3189/S0022143000030355}{\nolinkurl{doi:10.3189/S0022143000030355}}.
\bibitem{Tonnies1971} J. J. Tonnies, K. A. Gschneidner Jr., F. H. Spedding, Elastic moduli and thermal expansion of lutetium single crystals from 4.2 to 300 K, J. Appl. Phys. \textbf{42}, 3275-3283 (1971), \href{https://doi.org/10.1063/1.1660725}{\nolinkurl{doi:10.1063/1.1660725}}.
\bibitem{LedbetterTanaka2009} H. Ledbetter, T. Tanaka, Elastic-stiffness coefficients of titanium diboride, J. Res. Natl. Inst. Stand. Technol. \textbf{114}, 333-339 (2009), \href{https://doi.org/10.6028/jres.114.024}{\nolinkurl{doi:10.6028/jres.114.024}}.
\bibitem{Kamitani1997} K. Kamitani, M. Grimsditch, J. C. Nipko, C.-K. Loong, M. Okada, I. Kimura, The elastic constants of silicon carbide: A Brillouin-scattering study of 4H and 6H SiC single crystals, J. Appl. Phys. \textbf{82}, 3152-3154 (1997), \href{https://doi.org/10.1063/1.366100}{\nolinkurl{doi:10.1063/1.366100}}.
\bibitem{Bosak2006} A. Bosak, J. Serrano, M. Krisch, K. Watanabe, T. Taniguchi, H. Kanda, Elasticity of hexagonal boron nitride: Inelastic x-ray scattering measurements, Phys. Rev. B \textbf{73}, 041402(R) (2006), \href{https://doi.org/10.1103/PhysRevB.73.041402}{\nolinkurl{doi:10.1103/PhysRevB.73.041402}}.
\bibitem{Okamoto2003} N. L. Okamoto, M. Kusakari, K. Tanaka, H. Inui, M. Yamaguchi, S. Otani, Temperature dependence of thermal expansion and elastic constants of single crystals of ZrB2 and the suitability of ZrB2 as a substrate for GaN film, J. Appl. Phys. \textbf{93}, 88-93 (2003), \href{https://doi.org/10.1063/1.1525404}{\nolinkurl{doi:10.1063/1.1525404}}.
\bibitem{Okamoto2010} N. L. Okamoto, M. Kusakari, K. Tanaka, H. Inui, S. Otani, Anisotropic elastic constants and thermal expansivities in monocrystal CrB2, TiB2, and ZrB2, Acta Mater. \textbf{58}, 76-84 (2010), \href{https://doi.org/10.1016/j.actamat.2009.08.058}{\nolinkurl{doi:10.1016/j.actamat.2009.08.058}}.
\bibitem{Chu1996} F. Chu, M. Lei, S. A. Maloy, J. J. Petrovic, T. E. Mitchell, Elastic properties of C40 transition metal disilicides, Acta Mater. \textbf{44}, 3035-3048 (1996), \href{https://doi.org/10.1016/1359-6454(95)00442-4}{\nolinkurl{doi:10.1016/1359-6454(95)00442-4}}.
\bibitem{Pantea2009} C. Pantea, I. Stroe, H. Ledbetter, J. B. Betts, Y. Zhao, L. L. Daemen, H. Cynn, A. Migliori, Elastic constants of osmium between 5 and 300 K, Phys. Rev. B \textbf{80}, 024112 (2009), \href{https://doi.org/10.1103/PhysRevB.80.024112}{\nolinkurl{doi:10.1103/PhysRevB.80.024112}}.
\bibitem{Shannette1968} G. W. Shannette, The single crystalline elastic constants of the MgCu2-MgZn2 system, Ph.D. thesis, Iowa State University, Ames (University Microfilms 69-9893) (1968), \href{https://doi.org/10.31274/rtd-180817-724}{\nolinkurl{doi:10.31274/rtd-180817-724}}.
\bibitem{Honma1983} Y. Honma, M. Yamada, K. Yamamoto, K. Abe, Elastic Constants of GaS and GaSe Layered Crystals Determined by Brillouin Scattering, J. Phys. Soc. Jpn. \textbf{52}, 2777-2783 (1983), \href{https://doi.org/10.1143/JPSJ.52.2777}{\nolinkurl{doi:10.1143/JPSJ.52.2777}}.
\bibitem{Sha1994} M. C. Sha, Z. Li, R. C. Bradt, Single-crystal elastic constants of fluorapatite, Ca5F(PO4)3, J. Appl. Phys. \textbf{75}, 7784-7787 (1994), \href{https://doi.org/10.1063/1.357030}{\nolinkurl{doi:10.1063/1.357030}}.
\bibitem{WangLiZhangWang1986} J. Wang, H. Li, L. Zhang, R. Wang (Wang Ji-fang, Li Hua-li, Zhang Liang-kun, Wang Ru-ju), The elastic moduli of alpha-LiIO3 crystal (Chinese title: measurement of the elastic moduli of alpha-LiIO3 by the pulse-echo overlap method), Acta Acustica (Sheng Xue Xue Bao) \textbf{11}, 338-343 (1986), \href{https://doi.org/10.15949/j.cnki.0371-0025.1986.06.002}{\nolinkurl{doi:10.15949/j.cnki.0371-0025.1986.06.002}}.
\bibitem{GodfreyPhilip1996} L. Godfrey, J. Philip, Ultrasonic measurement of the elastic constants of LiKSO4 between 300 and 370 K, Solid State Commun. \textbf{97}, 635-638 (1996), \href{https://doi.org/10.1016/0038-1098(95)00577-3}{\nolinkurl{doi:10.1016/0038-1098(95)00577-3}}.
\bibitem{Vogelgesang2000} R. Vogelgesang, M. Grimsditch, J. S. Wallace, The elastic constants of single crystal beta-Si3N4, Appl. Phys. Lett. \textbf{76}, 982-984 (2000), \href{https://doi.org/10.1063/1.125913}{\nolinkurl{doi:10.1063/1.125913}}.
\bibitem{Ogi2006} H. Ogi, T. Ohmori, N. Nakamura, M. Hirao, Elastic, anelastic, and piezoelectric coefficients of alpha-quartz determined by resonance ultrasound spectroscopy, J. Appl. Phys. \textbf{100}, 053511 (2006), \href{https://doi.org/10.1063/1.2335684}{\nolinkurl{doi:10.1063/1.2335684}}.
\bibitem{Wachtman1960} J. B. Wachtman, Jr., W. E. Tefft, D. G. Lam, Jr., R. P. Stinchfield, Elastic constants of synthetic single crystal corundum at room temperature, J. Res. Natl. Bur. Stand. A (Phys. Chem.) \textbf{64A}, 213-228 (1960), \href{https://doi.org/10.6028/jres.064a.022}{\nolinkurl{doi:10.6028/jres.064a.022}}.
\bibitem{Chen2001} C.-C. Chen, C.-C. Lin, L.-G. Liu, S. V. Sinogeikin, J. D. Bass, Elasticity of single-crystal calcite and rhodochrosite by Brillouin spectroscopy, Am. Mineral. \textbf{86}, 1525-1529 (2001), \href{https://doi.org/10.2138/am-2001-11-1222}{\nolinkurl{doi:10.2138/am-2001-11-1222}}.
\bibitem{Ogi2002} H. Ogi, Y. Kawasaki, M. Hirao, H. Ledbetter, Acoustic spectroscopy of lithium niobate: Elastic and piezoelectric coefficients, J. Appl. Phys. \textbf{92}, 2451-2456 (2002), \href{https://doi.org/10.1063/1.1497702}{\nolinkurl{doi:10.1063/1.1497702}}.
\bibitem{Eckstein1960} Y. Eckstein, A. W. Lawson, D. H. Reneker, Elastic Constants of Bismuth, J. Appl. Phys. \textbf{31}, 1534-1538 (1960), \href{https://doi.org/10.1063/1.1735888}{\nolinkurl{doi:10.1063/1.1735888}}.
\bibitem{EpsteinDeBretteville1965} S. Epstein, A. P. deBretteville, Jr, Elastic Constants of and Wave Propagation in Antimony and Bismuth, Phys. Rev. \textbf{138}, A771-A779 (1965), \href{https://doi.org/10.1103/PhysRev.138.A771}{\nolinkurl{doi:10.1103/PhysRev.138.A771}}.
\bibitem{PaceSaunders1971} N. G. Pace, G. A. Saunders, Elastic wave propagation in the group VB semimetals, J. Phys. Chem. Solids \textbf{32}, 1585-1601 (1971), \href{https://doi.org/10.1016/S0022-3697(71)80052-5}{\nolinkurl{doi:10.1016/S0022-3697(71)80052-5}}.
\bibitem{SmithWelsh1971} R. T. Smith, F. S. Welsh, Temperature Dependence of the Elastic, Piezoelectric, and Dielectric Constants of Lithium Tantalate and Lithium Niobate, J. Appl. Phys. \textbf{42}, 2219-2230 (1971), \href{https://doi.org/10.1063/1.1660528}{\nolinkurl{doi:10.1063/1.1660528}}.
\bibitem{Jenkins1972} J. O. Jenkins, J. A. Rayne, R. W. Ure, Jr, Elastic Moduli and Phonon Properties of Bi2Te3 (with Erratum, Phys. Rev. B 6, 1609 (1972), doi 10.1103/PhysRevB.6.1609.5), Phys. Rev. B \textbf{5}, 3171-3184 (1972), \href{https://doi.org/10.1103/PhysRevB.5.3171}{\nolinkurl{doi:10.1103/PhysRevB.5.3171}}.
\bibitem{Chen2006} P.-F. Chen, L.-Y. Chiao, P.-H. Huang, Y.-J. Yang, L.-G. Liu, Elasticity of magnesite and dolomite from a genetic algorithm for inverting Brillouin spectroscopy measurements, Phys. Earth Planet. Inter. \textbf{155}, 73-86 (2006), \href{https://doi.org/10.1016/j.pepi.2005.10.004}{\nolinkurl{doi:10.1016/j.pepi.2005.10.004}}.
\bibitem{Ramachandran1982} V. Ramachandran, M. M. Ibrahim, E. S. R. Gopal, V. C. Padaki, Elastic constants of sodium nitrate from 77 to 300 K, Phys. Status Solidi A \textbf{69}, 407-411 (1982), \href{https://doi.org/10.1002/pssa.2210690141}{\nolinkurl{doi:10.1002/pssa.2210690141}}.
\bibitem{Ozkan1979} H. Ozkan, Elastic constants of tourmaline, J. Appl. Phys. \textbf{50}, 6006-6008 (1979), \href{https://doi.org/10.1063/1.326707}{\nolinkurl{doi:10.1063/1.326707}}.
\bibitem{RoyerDieulesaint1979} D. Royer, E. Dieulesaint, Elastic and piezoelectric constants of trigonal selenium and tellurium crystals, J. Appl. Phys. \textbf{50}, 4042-4045 (1979), \href{https://doi.org/10.1063/1.326485}{\nolinkurl{doi:10.1063/1.326485}}.
\bibitem{ChangBarsch1976} Z.-P. Chang, G. R. Barsch, Elastic Constants and Thermal Expansion of Berlinite, IEEE Trans. Sonics Ultrason. \textbf{SU-23}, 127-135 (1976), \href{https://doi.org/10.1109/T-SU.1976.30849}{\nolinkurl{doi:10.1109/T-SU.1976.30849}}.
\bibitem{Ogi2003} H. Ogi, N. Nakamura, K. Sato, M. Hirao, S. Uda, Elastic, anelastic, and piezoelectric coefficients of langasite: resonance ultrasound spectroscopy with laser-Doppler interferometry, IEEE Trans. Ultrason. Ferroelectr. Freq. Control \textbf{50}, 553-560 (2003), \href{https://doi.org/10.1109/TUFFC.2003.1201468}{\nolinkurl{doi:10.1109/TUFFC.2003.1201468}}.
\bibitem{Xia1998} X. Xia, D. J. Weidner, H. Zhao, Equation of state of brucite: Single-crystal Brillouin spectroscopy study and polycrystalline pressure-volume-temperature measurement, Am. Mineral. \textbf{83}, 68-74 (1998), \href{https://doi.org/10.2138/am-1998-1-207}{\nolinkurl{doi:10.2138/am-1998-1-207}}.
\bibitem{SanchezValle2011} C. Sanchez-Valle, S. Ghosh, A. D. Rosa, Sound velocities of ferromagnesian carbonates and the seismic detection of carbonates in eclogites and the mantle, Geophys. Res. Lett. \textbf{38}, L24315 (2011), \href{https://doi.org/10.1029/2011GL049981}{\nolinkurl{doi:10.1029/2011GL049981}}.
\bibitem{Majzlan2006} J. Majzlan, S. Speziale, T. S. Duffy, P. C. Burns, Single-crystal elastic properties of alunite, KAl3(SO4)2(OH)6, Phys. Chem. Miner. \textbf{33}, 567-573 (2006), \href{https://doi.org/10.1007/s00269-006-0104-z}{\nolinkurl{doi:10.1007/s00269-006-0104-z}}.
\bibitem{Breuer2020} S. Breuer, M. Schwotzer, S. Speziale, F. R. Schilling, Thermoelastic properties of synthetic single crystal portlandite Ca(OH)2 - Temperature-dependent thermal diffusivity with derived thermal conductivity and elastic constants at ambient conditions, Cem. Concr. Res. \textbf{137}, 106199 (2020), \href{https://doi.org/10.1016/j.cemconres.2020.106199}{\nolinkurl{doi:10.1016/j.cemconres.2020.106199}}.
\bibitem{Speziale2008Ett} S. Speziale, F. Jiang, Z. Mao, P. J. M. Monteiro, H.-R. Wenk, T. S. Duffy, F. R. Schilling, Single-crystal elastic constants of natural ettringite, Cem. Concr. Res. \textbf{38}, 885-889 (2008), \href{https://doi.org/10.1016/j.cemconres.2008.02.004}{\nolinkurl{doi:10.1016/j.cemconres.2008.02.004}}.
\bibitem{AlbertsBoeyens1976} H. L. Alberts, J. C. A. Boeyens, The elastic constants and distance dependence of the magnetic interactions of Cr2O3, J. Magn. Magn. Mater. \textbf{2}, 327-333 (1976), \href{https://doi.org/10.1016/0304-8853(76)90044-5}{\nolinkurl{doi:10.1016/0304-8853(76)90044-5}}.
\bibitem{Rosa2012} A. D. Rosa, C. Sanchez-Valle, S. Ghosh, Elasticity of phase D and implication for the degree of hydration of deep subducted slabs, Geophys. Res. Lett. \textbf{39}, L06304 (2012), \href{https://doi.org/10.1029/2012GL050927}{\nolinkurl{doi:10.1029/2012GL050927}}.
\bibitem{Siersch2021} N. C. Siersch, A. Kurnosov, G. Criniti, T. Ishii, T. Boffa Ballaran, D. J. Frost, The elastic properties and anisotropic behavior of MgSiO3 akimotoite at transition zone pressures, Phys. Earth Planet. Inter. \textbf{320}, 106786 (2021), \href{https://doi.org/10.1016/j.pepi.2021.106786}{\nolinkurl{doi:10.1016/j.pepi.2021.106786}}.
\bibitem{Pennacchioni2022} L. Pennacchioni, Elastic properties of carbonates, PhD thesis, Goethe-Universität Frankfurt am Main, Ch. 6 (pp. 123-129) and Appendix D, Table D.2 (p. 166) (2022).
\bibitem{YeganehHaeriWeidner1989} A. Yeganeh-Haeri, D. J. Weidner, Elasticity of a beryllium silicate (phenacite: Be2SiO4), Phys. Chem. Minerals \textbf{16}, 360-364 (1989), \href{https://doi.org/10.1007/BF00199556}{\nolinkurl{doi:10.1007/BF00199556}}.
\bibitem{Isaak1998} D. G. Isaak, J. D. Carnes, O. L. Anderson, H. Cynn, E. Hake, Elasticity of TiO2 rutile to 1800 K, Phys. Chem. Miner. \textbf{26}, 31-43 (1998), \href{https://doi.org/10.1007/s002690050158}{\nolinkurl{doi:10.1007/s002690050158}}.
\bibitem{Ogi2004} H. Ogi, M. Fukunaga, M. Hirao, H. Ledbetter, Elastic constants, internal friction, and piezoelectric coefficient of alpha-TeO2, Phys. Rev. B \textbf{69}, 024104 (2004), \href{https://doi.org/10.1103/PhysRevB.69.024104}{\nolinkurl{doi:10.1103/PhysRevB.69.024104}}.
\bibitem{RayneChandrasekhar1960} J. A. Rayne, B. S. Chandrasekhar, Elastic Constants of beta Tin from 4.2 K to 300 K, Phys. Rev. \textbf{120}, 1658-1663 (1960), \href{https://doi.org/10.1103/PhysRev.120.1658}{\nolinkurl{doi:10.1103/PhysRev.120.1658}}.
\bibitem{Luu2025} A. Luu, W.-Y. Zhou, X. Zhong, M. Hao, P. Dera, J. S. Zhang, High P-T single-crystal elasticity of zircon by Brillouin spectroscopy, Am. Mineral. \textbf{110}, 1437-1445 (2025), \href{https://doi.org/10.2138/am-2024-9458}{\nolinkurl{doi:10.2138/am-2024-9458}}.
\bibitem{Weidner1982} D. J. Weidner, J. D. Bass, A. E. Ringwood, W. Sinclair, The single-crystal elastic moduli of stishovite, J. Geophys. Res. \textbf{87}, 4740-4746 (1982), \href{https://doi.org/10.1029/JB087iB06p04740}{\nolinkurl{doi:10.1029/JB087iB06p04740}}.
\bibitem{Singh2024} V. Singh, M. B. Singh, S. Nair, Resonant ultrasound spectroscopy of single crystalline KH2PO4, Solid State Commun. \textbf{380}, 115424 (2024), \href{https://doi.org/10.1016/j.ssc.2024.115424}{\nolinkurl{doi:10.1016/j.ssc.2024.115424}}.
\bibitem{BerlincourtJaffe1958} D. Berlincourt, H. Jaffe, Elastic and Piezoelectric Coefficients of Single-Crystal Barium Titanate, Phys. Rev. \textbf{111}, 143-148 (1958), \href{https://doi.org/10.1103/PhysRev.111.143}{\nolinkurl{doi:10.1103/PhysRev.111.143}}.
\bibitem{ChangGraham1975} E. Chang, E. K. Graham, The elastic constants of cassiterite SnO2 and their pressure and temperature dependence, J. Geophys. Res. \textbf{80}, 2595-2599 (1975), \href{https://doi.org/10.1029/JB080i017p02595}{\nolinkurl{doi:10.1029/JB080i017p02595}}.
\bibitem{ChandrasekharRayne1961} B. S. Chandrasekhar, J. A. Rayne, Elastic Constants of Indium from 1.4 to 300 K, Phys. Rev. \textbf{124}, 1011-1014 (1961), \href{https://doi.org/10.1103/PhysRev.124.1011}{\nolinkurl{doi:10.1103/PhysRev.124.1011}}.
\bibitem{Vassiliou1985} J. K. Vassiliou, Pressure dependence of the elastic moduli of single crystal MgF2 to 1 GPa, J. Appl. Phys. \textbf{57}, 4543-4547 (1985), \href{https://doi.org/10.1063/1.335356}{\nolinkurl{doi:10.1063/1.335356}}.
\bibitem{Wu1976} A. Y. Wu, Elastic properties of single-crystal NiF2, Phys. Rev. B \textbf{13}, 4857-4867 (1976), \href{https://doi.org/10.1103/PhysRevB.13.4857}{\nolinkurl{doi:10.1103/PhysRevB.13.4857}}.
\bibitem{Rimai1977} D. S. Rimai, Elastic properties of ZnF2 between 4.2 and 300 K, Phys. Rev. B \textbf{16}, 4069-4077 (1977), \href{https://doi.org/10.1103/PhysRevB.16.4069}{\nolinkurl{doi:10.1103/PhysRevB.16.4069}}.
\bibitem{Hailing1982} T. Hailing, G. A. Saunders, W. A. Lambson, R. S. Feigelson, Elastic behaviour of the chalcopyrite CdGeAs2, J. Phys. C: Solid State Phys. \textbf{15}, 1399-1418 (1982), \href{https://doi.org/10.1088/0022-3719/15/7/010}{\nolinkurl{doi:10.1088/0022-3719/15/7/010}}.
\bibitem{Sun2008PETN} B. Sun, J. M. Winey, N. Hemmi, Z. A. Dreger, K. A. Zimmerman, Y. M. Gupta, D. H. Torchinsky, K. A. Nelson, Second-order elastic constants of pentaerythritol tetranitrate and cyclotrimethylene trinitramine using impulsive stimulated thermal scattering, J. Appl. Phys. \textbf{104}, 073517 (2008), \href{https://doi.org/10.1063/1.2981044}{\nolinkurl{doi:10.1063/1.2981044}}.
\bibitem{FarleySaunders1972} J. M. Farley, G. A. Saunders, Ultrasonic study of the elastic behaviour of calcium tungstate between 1.5 K and 300 K, J. Phys. C: Solid State Phys. \textbf{5}, 3021-3037 (1972), \href{https://doi.org/10.1088/0022-3719/5/21/008}{\nolinkurl{doi:10.1088/0022-3719/5/21/008}}.
\bibitem{Coquin1971} G. A. Coquin, D. A. Pinnow, A. W. Warner, Physical properties of lead molybdate relevant to acousto-optic device applications, J. Appl. Phys. \textbf{42}, 2162-2168 (1971), \href{https://doi.org/10.1063/1.1660520}{\nolinkurl{doi:10.1063/1.1660520}}.
\bibitem{Wachtman1968} J. B. Wachtman, Jr., W. S. Brower, E. N. Farabaugh, Elastic constants of single crystal calcium molybdate (CaMoO4), J. Am. Ceram. Soc. \textbf{51}, 341-344 (1968), \href{https://doi.org/10.1111/j.1151-2916.1968.tb15950.x}{\nolinkurl{doi:10.1111/j.1151-2916.1968.tb15950.x}}.
\bibitem{FarleySaundersChung1973} J. M. Farley, G. A. Saunders, D. Y. Chung, The elastic constants of strontium molybdate (ultrasound velocity data), J. Phys. C: Solid State Phys. \textbf{6}, 2010-2019 (1973), \href{https://doi.org/10.1088/0022-3719/6/12/004}{\nolinkurl{doi:10.1088/0022-3719/6/12/004}}.
\bibitem{BlanchfieldSaunders1979} P. Blanchfield, G. A. Saunders, The elastic constants and acoustic symmetry of LiYF4, J. Phys. C: Solid State Phys. \textbf{12}, 4673-4689 (1979), \href{https://doi.org/10.1088/0022-3719/12/22/010}{\nolinkurl{doi:10.1088/0022-3719/12/22/010}}.
\bibitem{Balodhi2022} A. Balodhi, J. Torres, R. Juneja, K. B. Chang, A. Brady, S. K. Chakrapani, L. R. Lindsay, R. P. Hermann, A. Zevalkink, Determination of single-crystal elastic moduli of LiREF4 (RE = Y, Gd, and Tb) by resonant ultrasound spectroscopy, J. Appl. Phys. \textbf{132}, 175110 (2022), \href{https://doi.org/10.1063/5.0109940}{\nolinkurl{doi:10.1063/5.0109940}}.
\bibitem{MartynyukLototska2015} I. Martynyuk-Lototska, O. Mys, M. Kushnirevych, O. Krupych, R. Vlokh, Acoustic anisotropy for acoustooptic NaBi(MoO4)2 crystals, Ukr. J. Phys. Opt. \textbf{16}, 69-76 (2015), \href{https://doi.org/10.3116/16091833/16/2/69/2015}{\nolinkurl{doi:10.3116/16091833/16/2/69/2015}}.
\bibitem{Sumino1977} Y. Sumino, O. Nishizawa, T. Goto, I. Ohno, M. Ozima, Temperature variation of elastic constants of single-crystal forsterite between -190 and 400 C, J. Phys. Earth \textbf{25}, 377-392 (1977), \href{https://doi.org/10.4294/jpe1952.25.377}{\nolinkurl{doi:10.4294/jpe1952.25.377}}.
\bibitem{FisherMcSkimin1958} E. S. Fisher, H. J. McSkimin, Adiabatic elastic moduli of single crystal alpha-uranium, J. Appl. Phys. \textbf{29}, 1473-1484 (1958), \href{https://doi.org/10.1063/1.1722972}{\nolinkurl{doi:10.1063/1.1722972}}.
\bibitem{Liu2005} L.-G. Liu, C.-C. Chen, C.-C. Lin, Y.-J. Yang, Elasticity of single-crystal aragonite by Brillouin spectroscopy, Phys. Chem. Minerals \textbf{32}, 97-102 (2005), \href{https://doi.org/10.1007/s00269-005-0454-y}{\nolinkurl{doi:10.1007/s00269-005-0454-y}}.
\bibitem{Abramson1997} E. H. Abramson, J. M. Brown, L. J. Slutsky, J. Zaug, The elastic constants of San Carlos olivine to 17 GPa, J. Geophys. Res. Solid Earth \textbf{102}, 12253-12263 (1997), \href{https://doi.org/10.1029/97JB00682}{\nolinkurl{doi:10.1029/97JB00682}}.
\bibitem{Tennakoon2018} S. Tennakoon, Y. Peng, M. Mookherjee, S. Speziale, G. Manthilake, T. Besara, L. Andreu, F. Rivera, Single crystal elasticity of natural topaz at high-temperatures, Sci. Rep. \textbf{8}, 1372 (2018), \href{https://doi.org/10.1038/s41598-017-17856-3}{\nolinkurl{doi:10.1038/s41598-017-17856-3}}.
\bibitem{Jackson1999} J. M. Jackson, S. V. Sinogeikin, J. D. Bass, Elasticity of MgSiO3 orthoenstatite, Am. Mineral. \textbf{84}, 677-680 (1999), \href{https://doi.org/10.2138/am-1999-0421}{\nolinkurl{doi:10.2138/am-1999-0421}}.
\bibitem{VaughanWeidner1978} M. T. Vaughan, D. J. Weidner, The relationship of elasticity and crystal structure in andalusite and sillimanite, Phys. Chem. Minerals \textbf{3}, 133-144 (1978), \href{https://doi.org/10.1007/BF00308117}{\nolinkurl{doi:10.1007/BF00308117}}.
\bibitem{Toohill1999} K. Toohill, S. Siegesmund, J. D. Bass, Sound velocities and elasticity of cordierite and implications for deep crustal seismic anisotropy, Phys. Chem. Minerals \textbf{26}, 333-343 (1999), \href{https://doi.org/10.1007/s002690050193}{\nolinkurl{doi:10.1007/s002690050193}}.
\bibitem{Criniti2021} G. Criniti, A. Kurnosov, T. Boffa Ballaran, D. J. Frost, Single-crystal elasticity of MgSiO3 bridgmanite to mid-lower mantle pressure, J. Geophys. Res. Solid Earth \textbf{126}, e2020JB020967 (2021), \href{https://doi.org/10.1029/2020JB020967}{\nolinkurl{doi:10.1029/2020JB020967}}.
\bibitem{SanchezValle2005} C. Sanchez-Valle, S. V. Sinogeikin, Z. A. D. Lethbridge, R. I. Walton, C. W. Smith, K. E. Evans, J. D. Bass, Brillouin scattering study on the single-crystal elastic properties of natrolite and analcime zeolites, J. Appl. Phys. \textbf{98}, 053508 (2005), \href{https://doi.org/10.1063/1.2014932}{\nolinkurl{doi:10.1063/1.2014932}}.
\bibitem{WangGuptaSimmons1975} H. Wang, M. C. Gupta, G. Simmons, Chrysoberyl (Al2BeO4): Anomaly in velocity-density systematics, J. Geophys. Res. \textbf{80}, 3761-3764 (1975), \href{https://doi.org/10.1029/JB080i026p03761}{\nolinkurl{doi:10.1029/JB080i026p03761}}.
\bibitem{SeshagiriRao1951} T. Seshagiri Rao, Elastic constants of barytes and celestite, Proc. Indian Acad. Sci. A \textbf{33}, 251-256 (1951), \href{https://doi.org/10.1007/BF03173258}{\nolinkurl{doi:10.1007/BF03173258}}.
\bibitem{Johnson2026} M. A. Johnson, W. Su, J.-S. Hu, J. S. Zhang, Single-crystal elasticity of celestine at ambient conditions, Am. Mineral. \textbf{111}, 1324-1329 (2026), \href{https://doi.org/10.2138/am-2025-10010}{\nolinkurl{doi:10.2138/am-2025-10010}}.
\bibitem{Sumino1979} Y. Sumino, The elastic constants of Mn2SiO4, Fe2SiO4 and Co2SiO4, and the elastic properties of olivine group minerals at high temperature, J. Phys. Earth \textbf{27}, 209-238 (1979), \href{https://doi.org/10.4294/jpe1952.27.209}{\nolinkurl{doi:10.4294/jpe1952.27.209}}.
\bibitem{Wang2022Egg} B. Wang, Y. Zhang, S. Fu, W. Yan, E. Takahashi, L. Li, J.-F. Lin, M. Song, Single-crystal elasticity of phase Egg AlSiO3OH and delta-AlOOH by Brillouin spectroscopy, Am. Mineral. \textbf{107}, 147-152 (2022), \href{https://doi.org/10.2138/am-2022-8056}{\nolinkurl{doi:10.2138/am-2022-8056}}.
\bibitem{Mao2007} Z. Mao, F. Jiang, T. S. Duffy, Single-crystal elasticity of zoisite Ca2Al3Si3O12(OH) by Brillouin scattering, Am. Mineral. \textbf{92}, 570-576 (2007), \href{https://doi.org/10.2138/am.2007.2329}{\nolinkurl{doi:10.2138/am.2007.2329}}.
\bibitem{Schilling2003} F. R. Schilling, S. V. Sinogeikin, J. D. Bass, Single-crystal elastic properties of lawsonite and their variation with temperature, Phys. Earth Planet. Inter. \textbf{136}, 107-118 (2003), \href{https://doi.org/10.1016/S0031-9201(03)00024-4}{\nolinkurl{doi:10.1016/S0031-9201(03)00024-4}}.
\bibitem{Janovska2012} M. Janovska, P. Sedlak, H. Seiner, M. Landa, P. Marton, P. Ondrejkovic, J. Hlinka, Anisotropic elasticity of DyScO3 substrates, J. Phys.: Condens. Matter \textbf{24}, 385404 (2012), \href{https://doi.org/10.1088/0953-8984/24/38/385404}{\nolinkurl{doi:10.1088/0953-8984/24/38/385404}}.
\bibitem{Jiang2008} F. Jiang, J. Majzlan, S. Speziale, D. He, T. S. Duffy, Single-crystal elasticity of diaspore, AlOOH, to 12 GPa by Brillouin scattering, Phys. Earth Planet. Inter. \textbf{170}, 221-228 (2008), \href{https://doi.org/10.1016/j.pepi.2008.05.011}{\nolinkurl{doi:10.1016/j.pepi.2008.05.011}}.
\bibitem{Waeselmann2016} N. Waeselmann, J. M. Brown, R. J. Angel, N. Ross, J. Zhao, W. Kaminsky, The elastic tensor of monoclinic alkali feldspars, Am. Mineral. \textbf{101}, 1228-1231 (2016), \href{https://doi.org/10.2138/am-2016-5583}{\nolinkurl{doi:10.2138/am-2016-5583}}.
\bibitem{IsaakOhno2003} D. G. Isaak, I. Ohno, Elastic constants of chrome-diopside: application of resonant ultrasound spectroscopy to monoclinic single-crystals, Phys. Chem. Miner. \textbf{30}, 430-439 (2003), \href{https://doi.org/10.1007/s00269-003-0334-2}{\nolinkurl{doi:10.1007/s00269-003-0334-2}}.
\bibitem{BrownAbramson2016} J. M. Brown, E. H. Abramson, Elasticity of calcium and calcium-sodium amphiboles, Phys. Earth Planet. Inter. \textbf{261}, 161-171 (2016), \href{https://doi.org/10.1016/j.pepi.2016.10.010}{\nolinkurl{doi:10.1016/j.pepi.2016.10.010}}.
\bibitem{Bezacier2010} L. Bezacier, B. Reynard, J. D. Bass, J. Wang, D. Mainprice, Elasticity of glaucophane, seismic velocities and anisotropy of the subducted oceanic crust, Tectonophysics \textbf{494}, 201-210 (2010), \href{https://doi.org/10.1016/j.tecto.2010.09.011}{\nolinkurl{doi:10.1016/j.tecto.2010.09.011}}.
\bibitem{Hao2019} M. Hao, C. E. Pierotti, S. Tkachev, V. Prakapenka, J. S. Zhang, The single-crystal elastic properties of the jadeite-diopside solid solution and their implications for the composition-dependent seismic properties of eclogite, Am. Mineral. \textbf{104}, 1016-1021 (2019), \href{https://doi.org/10.2138/am-2019-6990}{\nolinkurl{doi:10.2138/am-2019-6990}}.
\bibitem{Bhagat1992} S. S. Bhagat, J. D. Bass, J. R. Smyth, Single-crystal elastic properties of omphacite-C2/c by Brillouin spectroscopy, J. Geophys. Res. \textbf{97}, 6843-6848 (1992), \href{https://doi.org/10.1029/92JB00030}{\nolinkurl{doi:10.1029/92JB00030}}.
\bibitem{KandelinWeidner1988b} J. Kandelin, D. J. Weidner, Elastic properties of hedenbergite, J. Geophys. Res. \textbf{93}, 1063-1072 (1988), \href{https://doi.org/10.1029/JB093iB02p01063}{\nolinkurl{doi:10.1029/JB093iB02p01063}}.
\bibitem{VaughanGuggenheim1986} M. T. Vaughan, S. Guggenheim, Elasticity of muscovite and its relationship to crystal structure, J. Geophys. Res. \textbf{91}, 4657-4664 (1986), \href{https://doi.org/10.1029/JB091iB05p04657}{\nolinkurl{doi:10.1029/JB091iB05p04657}}.
\bibitem{Adachi2018} K. Adachi, H. Ogi, N. Takeuchi, N. Nakamura, H. Watanabe, T. Ito, Y. Ozaki, Unusual elasticity of monoclinic beta-Ga2O3, J. Appl. Phys. \textbf{124}, 085102 (2018), \href{https://doi.org/10.1063/1.5047017}{\nolinkurl{doi:10.1063/1.5047017}}.
\bibitem{Mazur2012KYW} M. M. Mazur, F. A. Kuznetsov, L. I. Mazur, A. A. Pavlyuk, V. I. Pustovoit, Elastic and photoelastic properties of KY(WO4)2 single crystals, Inorg. Mater. \textbf{48}, 67-73 (2012), \href{https://doi.org/10.1134/S0020168511120120}{\nolinkurl{doi:10.1134/S0020168511120120}}.
\bibitem{Brown2006} J. M. Brown, E. H. Abramson, R. J. Angel, Triclinic elastic constants for low albite, Phys. Chem. Miner. \textbf{33}, 256-265 (2006), \href{https://doi.org/10.1007/s00269-006-0074-1}{\nolinkurl{doi:10.1007/s00269-006-0074-1}}.
\bibitem{BrownAngelRoss2016} J. M. Brown, R. J. Angel, N. L. Ross, Elasticity of plagioclase feldspars, J. Geophys. Res. Solid Earth \textbf{121}, 663-675 (2016), \href{https://doi.org/10.1002/2015JB012736}{\nolinkurl{doi:10.1002/2015JB012736}}.
\bibitem{Krishnan1970} R. S. Krishnan, V. Radha, E. S. R. Gopal, The twenty-one elastic constants of triclinic copper sulphate pentahydrate, J. Indian Inst. Sci. \textbf{52}, 115-132 (1970).
\end{thebibliography}
\end{document}